\documentclass{svjour3} 
\smartqed 
\usepackage[utf8]{inputenc}

\usepackage{amsmath,amsfonts,amssymb,amsthm,eucal}
\usepackage{mathrsfs}
\usepackage{bm}
\usepackage{listings}
\usepackage{xcolor}
\usepackage{colortbl}
\usepackage{soul}
\usepackage{booktabs}
\usepackage{times}
\usepackage{float}
\usepackage{graphicx}
\usepackage{subcaption}
\usepackage{setspace}
\usepackage{enumerate}
\usepackage[letterpaper,margin=3cm]{geometry}
\usepackage[title]{appendix}
\usepackage{array}
\usepackage{comment}
\usepackage{tabularx}
\usepackage{multirow}
\usepackage{placeins}
\newcolumntype{M}[1]{>{\centering\arraybackslash}m{#1}}

\usepackage{hyperref}
\hypersetup{
  pdfstartview=XYZ,
  colorlinks=true,
  linkcolor=blue,
  urlcolor=blue,
  citecolor=blue,
  linktocpage=true
}

\usepackage{lipsum}
\usepackage[numbers]{natbib}
\usepackage{tikz,mathpazo}
\usetikzlibrary{shapes.geometric, arrows}
\usepackage{indentfirst}
\usepackage{caption}

\journalname{}

\usepackage{algorithm}
\usepackage{algorithmicx}
\theoremstyle{remark}

\title{Design of microstructure families with targeted homogenized properties from few-shot low-rank adaptation of pretrained foundation models}
\renewcommand{\makeheadbox}{}

\begin{document}

\titlerunning{Few-shot design of microstructure families with targeted homogenized properties}

\author{Kai Feng \and
        Nikolaos N. Vlassis
}

\institute{Kai Feng \at
Department of Mechanical and Aerospace Engineering, Rutgers University, Piscataway, NJ 08854
\and
Corresponding author: Nikolaos N. Vlassis \at
Assistant Professor, Department of Mechanical and Aerospace Engineering, Rutgers University, Piscataway, NJ 08854,
  Tel.: 848-445-5517,
  \email{nick.vlassis@rutgers.edu}
}

\date{December 23, 2026}

\maketitle

\begin{abstract}
Designing microstructures with prescribed effective properties requires generative models that produce realistic structures on demand. Such generative models are usually trained on tens of thousands of microstructures labeled with their properties. For a new material system, however, the data for the new microstructure family is limited, i.e., a set of microstructures that share a characteristic morphology may be known only from a few tens of images. Large pretrained image generators, trained on vast collections of natural images, provide strong visual priors and can be adapted to new image classes from few examples. Such text-to-image diffusion models, however, are conditioned only on text: adapted to a microstructure family, they reproduce its appearance but provide no control over the properties of the generated structures. We extend such a model to property-targeted microstructure design by adapting it in two stages with low-rank adapters: property conditioning is learned once from labeled microstructures of other families, and the appearance of a new family is learned from twenty of its images. Generated candidates are evaluated with a fast FFT-based homogenization solver, and the best candidate is selected. For two-phase microstructures from the MICRO2D dataset, the generated structures reproduce the morphology of the new family and closely follow prescribed homogenized elastic properties, and the approach transfers to other families without changes. Separating property learning from appearance learning is essential for this result. The approach therefore enables property-targeted design for microstructure families for which only a few images are available.
\end{abstract}

\keywords{Inverse microstructure design \and Low-rank adaptation \and Few-shot learning \and Foundation model \and Computational homogenization}

\section{Introduction}
\label{sec:intro}

The macroscopic properties of heterogeneous materials, such as composites, polycrystalline alloys, porous media, and architected materials, are governed by their microstructure, i.e., by the volume fractions, shapes, and spatial arrangement of the constituent phases~\cite{torquato2002random,nemat2013micromechanics,milton1995theory}. This structure--property relation is a cornerstone of computational materials design, which links processing, structure, and properties to tailor a material to a given application~\cite{olson1997computational,panchal2013key}. Advances in processing, in particular additive manufacturing, increasingly allow microstructures and architectures to be controlled deliberately~\cite{debroy2018additive,zheng2014ultralight,bertoldi2017flexible}. The inverse problem, finding microstructures that exhibit prescribed effective properties, has therefore become a central task of microstructure-sensitive design~\cite{fullwood2010microstructure,torquato2010optimal}. Computational microstructure generation is a key ingredient of this task, and it supplies candidate microstructures for design, representative volume elements for simulation, and data for surrogate models~\cite{bostanabad2018computational}. For a generated microstructure to be useful in design, two requirements must be met simultaneously. First, its homogenized properties must match the targets. Second, its morphology must be consistent with the material system under consideration, that is, with the microstructures that a given material and processing route can produce. We refer to a set of microstructures that share a characteristic morphology, such as the shape, size, and arrangement of grains or inclusions, as a microstructure family~\cite{chen2018computational}. A wide range of numerical methods has been developed to generate microstructures that meet one or both of these requirements.

Classical numerical approaches fall broadly into two groups. The first group generates microstructures that are morphologically or statistically representative of a material system. Polycrystals are commonly modeled by Voronoi and related tessellations~\cite{quey2011large}. Statistical reconstruction methods search for a microstructure whose descriptors, for example, two-point correlation functions, match those of a reference~\cite{yeong1998reconstructing,fullwood2008microstructure,xu2014descriptor,bostanabad2018computational}, and Gaussian random fields and local--global decompositions sample microstructures with prescribed two-point statistics efficiently~\cite{robertson2022efficient,robertson2023local}. These methods control the morphology, but not the effective properties, which are obtained only afterwards by homogenization~\cite{moulinec1998numerical}. Targeting properties with them requires an additional search in the space of descriptors, as in microstructure-sensitive design, with repeated reconstructions and property evaluations~\cite{fullwood2010microstructure}. The second group starts from the properties. Topology optimization, introduced with a homogenization-based material model~\cite{bendsoe1988generating} and since established as a general design method~\cite{bendsoe2004topology}, was extended to materials by inverse homogenization, which distributes material within a periodic unit cell such that its homogenized elasticity tensor matches a prescribed one~\cite{sigmund1994materials}. It has since been used to design a wide range of architected materials~\cite{osanov2016topology}. The morphology of the result, however, is determined by the parametrization and the optimizer, and it is not constrained to resemble a given microstructure family. Thus, the first group meets the morphological requirement but addresses the properties only indirectly, whereas the second group meets the property requirement but does not control the morphology. In both groups, every new target requires a new search or optimization with many forward evaluations.

Data-driven generative models offer an alternative approach. Once trained, a conditional generative model produces new microstructures by sampling, without re-optimizing for each target, so the training cost is shared across all subsequent targets. For example, generative adversarial networks (GANs)~\cite{goodfellow2020generative} trained on images of a single material generate statistically similar three-dimensional microstructures, for example from 10{,}647 subvolumes of one micro-CT image of a sandstone~\cite{mosser2017reconstruction} or from a single two-dimensional image~\cite{kench2021generating}, and the latent space of a GAN trained on 5{,}000 synthetic microstructures has been used for property-driven design~\cite{yang2018microstructural}. Variational autoencoders (VAEs) trained jointly with a property regressor on about 230{,}000 microstructures have enabled the inverse design of metamaterials~\cite{wang2020deep}. Denoising diffusion probabilistic models (DDPMs)~\cite{ho2020denoising}, which have surpassed GANs in image synthesis quality~\cite{dhariwal2021diffusion}, have since been applied to microstructure reconstruction conditioned on the material class, with 13{,}000 training images of 13 classes~\cite{dureth2023conditional}, or on spatial statistics~\cite{robertson2023local,buzzy2024statistically}, and to inverse design for prescribed nonlinear responses, with 60{,}000 and 53{,}007 microstructures paired with simulated responses~\cite{vlassis2023denoising,bastek2023inverse}. These models, however, are trained from scratch on the data of a fixed design space. Models that reproduce the morphology of a given material do not control its properties, whereas property-conditioned models are trained on the order of $10^4$ to $10^5$ microstructures with simulated properties. For a new microstructure family, such a set is often unavailable. In many applications, only a few images of the family exist, for example from experimental characterization. Training a generative model from scratch on so few images is prone to failure. GANs suffer from discriminator overfitting~\cite{karras2020training}, and diffusion models increasingly replicate their training images as the training set shrinks~\cite{somepalli2023diffusion}. Generating microstructures of a family known only from a few images, with targeted properties, therefore remains challenging.

In computer vision and natural language processing, the scarcity of task-specific data is commonly addressed with foundation models. Large models pretrained on broad data can be adapted to a wide range of downstream tasks, often from only a few examples~\cite{bommasani2021opportunities,brown2020language}. Text-to-image diffusion generative models can be adapted this way. Stable Diffusion~\cite{rombach2022high}, for example, is a latent diffusion model that is conditioned on text through a CLIP text encoder~\cite{radford2021clip} and trained on image--text pairs from LAION-5B~\cite{schuhmann2022laion}, a dataset of several billion such pairs. Such models can be adapted to a new subject or style from as few as three to five images~\cite{gal2023,ruiz2023dreambooth}. Parameter-efficient fine-tuning (PEFT) makes this adaptation inexpensive. For instance, low-rank adaptation (LoRA)~\cite{hu2022lora} keeps the pretrained weights frozen and trains only low-rank updates of selected weight matrices. Fine-tuned Stable Diffusion models have recently been applied to micrographs of ultrahigh-carbon steel, with 521 image--text pairs~\cite{phan2025parameter}, to X-ray computed tomography images of polymer-bonded explosives~\cite{fang2026data}, and to 1{,}000 computed tomography slices of sandstone~\cite{li2025efficient}. These adaptations use several hundred to a thousand images, about two orders of magnitude fewer than the property-conditioned models above. In these works, generation is conditioned on text, and in~\cite{phan2025parameter} additionally on processing parameters through learned embeddings; the homogenized properties of the generated microstructures are not prescribed. Text alone is poorly suited to prescribing them. A prompt can name a microstructure family, but a numerical target is not reliably followed.  In~\cite{li2025efficient}, the porosity stated in the prompt had little effect on the porosity of the generated images, which was governed mainly by the guidance scale. Adapted to a microstructure family, a text-conditioned model therefore reproduces its appearance but provides no control over its properties. Other conditioning mechanisms, such as ControlNet~\cite{zhang2023adding} and IP-Adapter~\cite{ye2023}, take spatial maps or reference images as input and do not accept scalar property targets either.

In this work, we extend a pretrained text-to-image diffusion model, Stable Diffusion~1.5~\cite{rombach2022high}, to the design of microstructure families with targeted homogenized properties when only a few images of the family are available. The approach rests on the observation that the two requirements stated above can be learned from different data. The property conditioning is learned once from labeled microstructures of other families, which are available in large numbers, whereas the appearance of a new family is learned from a few of its images. Accordingly, the model is adapted in two stages with two different functional LoRA adapters. In the first stage, a property encoder, which maps the target properties to conditioning tokens, and a property LoRA adapter are trained on nine microstructure families of the MICRO2D dataset~\cite{robertson2024micro2d}. In the second stage, both are frozen, and a family LoRA adapter is trained on $k = 20$ images of a new family. For each target, several candidates are generated, their properties are computed with an FFT-preconditioned finite element homogenization solver, and the candidate closest to the target is selected. This framework addresses the following questions: (a) the lack of quantitative property control in text-conditioned models when the target family is known only from a few images, by separating property learning from appearance learning; (b) the scatter of individual generations around the target, by selecting among several candidates evaluated with a homogenization solver and by estimating the number of candidates required as a function of the target modulus; and (c) the cost of covering a new family, which reduces to training a small adapter on a few of its images, requires only a moderate amount of labeled data from other families, and uses settings that transfer to other families without changes.

The remainder of this paper is organized as follows. Section~\ref{sec:method} states the problem and describes the method, including FFT-based computational homogenization, latent diffusion models, low-rank adaptation, the property encoder, the two-stage adaptation, and best-of-$N$ selection. Section~\ref{sec:implementation} describes the dataset, the homogenization solver, the training of the two adapters, and the procedure for generation, selection, and evaluation. Section~\ref{sec:results} presents the results for the target family, analyzes the contributions of the two stages and the sensitivity to the amount of training data, applies the approach to further families, compares it with a conditional DDPM trained from scratch, and discusses its limitations. Section~\ref{sec:conclusions} concludes the paper. The appendices describe the cross-attention computations in the UNet, the dataset and the validation of the solver, the implementation details, and the typical values of the unspecified properties.

\section{Methodology}
\label{sec:method}

This section describes the proposed framework in general form. Section~\ref{subsec:overview} states the problem and gives an overview of the workflow. Section~\ref{subsec:bg_homog} describes the FFT-based computational homogenization, which defines and computes the effective properties. Sections~\ref{subsec:bg_ldm} and~\ref{subsec:bg_peft} summarize latent diffusion models and low-rank adaptation. Sections~\ref{subsec:prop_encoder} to~\ref{subsec:selection} describe the property encoder, the two-stage adaptation, and the conditional generation with best-of-$N$ selection.

\subsection{Problem statement and overview}
\label{subsec:overview}

We consider two-phase microstructures that are represented as periodic binary images $\mathbf{x}$. The effective properties of a microstructure are collected in a property vector
\begin{equation}
  \mathbf{p} = \mathcal{H}(\mathbf{x}) \in \mathbb{R}^{n_p},
  \label{eq:homog_map}
\end{equation}
where $\mathcal{H}$ denotes computational homogenization and $n_p$ is the number of properties considered. As defined in Section~\ref{sec:intro}, a microstructure family is a set of microstructures that share a characteristic morphology. Two kinds of data are assumed to be available: a labeled dataset of several source families and a small set of images of a new target family that is not among the source families,
\begin{equation}
  \mathcal{D}_{\mathrm{src}} = \left\{ \left( \mathbf{x}^{(i)}, \mathbf{p}^{(i)}, y^{(i)} \right) \right\},
  \qquad
  \mathcal{D}_{\mathrm{tgt}} = \left\{ \left( \mathbf{x}^{(i)}, \mathbf{p}^{(i)}, y^{(i)} \right) \right\}_{i=1}^{k},
  \label{eq:datasets}
\end{equation}
where $y^{(i)}$ is the name of the family of $\mathbf{x}^{(i)}$, which is the same for all images of $\mathcal{D}_{\mathrm{tgt}}$. $\mathcal{D}_{\mathrm{src}}$ contains $M$ images of each source family, and $\mathcal{D}_{\mathrm{tgt}}$ contains $k \ll M$ images of the target family, with $k$ of the order of tens. Because the properties of any image can be computed with Eq.~\eqref{eq:homog_map}, the target images can be labeled at the cost of $k$ homogenizations. Given a target property vector $\mathbf{p}^{\mathrm{tgt}} \in \mathbb{R}^{n_p}$, of which some or all components are specified, the task is to generate microstructures that belong to the target family and whose properties $\mathcal{H}(\mathbf{x})$ match the specified components of $\mathbf{p}^{\mathrm{tgt}}$.

\begin{figure}[!htbp]
  \centering
  \includegraphics[width=\textwidth]{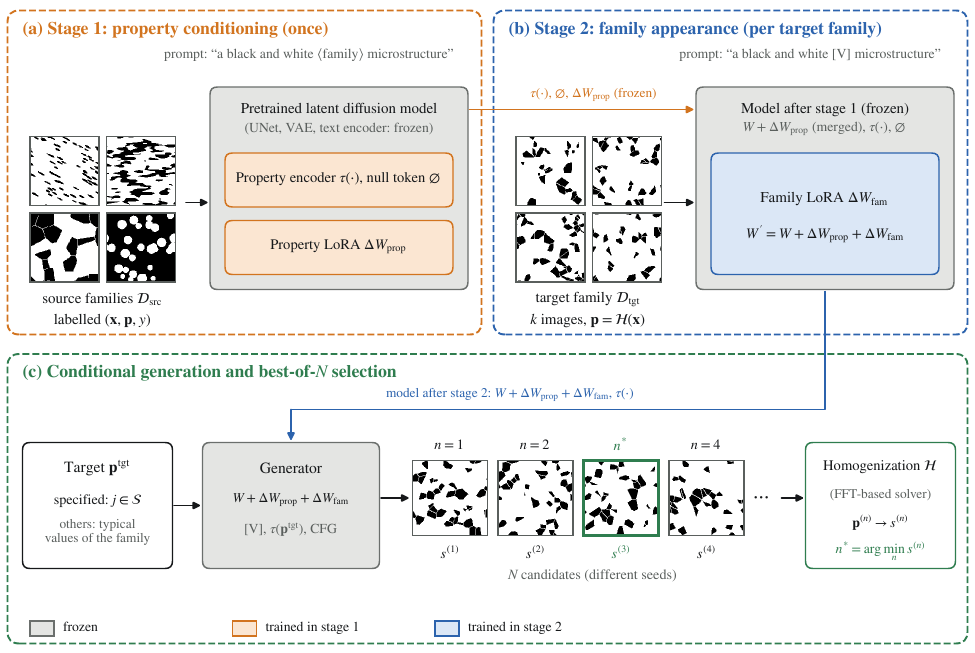}
  \caption{Overview of the proposed workflow: (a) stage~1, trained on the source families; (b) stage~2, performed for the target family; (c) conditional generation and best-of-$N$ selection, in which the selected candidate $n^{*}$ is marked by a green frame. Gray: frozen; orange: trained in stage~1; blue: trained in stage~2. Microstructure images are schematic.}
  \label{fig:workflow}
\end{figure}

The approach adapts a pretrained text-to-image latent diffusion model (Section~\ref{subsec:bg_ldm}) to this task in three steps (Fig.~\ref{fig:workflow}). In stage~1, a property encoder $\tau(\cdot)$, which maps a property vector to conditioning tokens, a null token $\varnothing$ for classifier-free guidance, and a property LoRA adapter $\Delta W_{\mathrm{prop}}$ are trained on $\mathcal{D}_{\mathrm{src}}$, while the pretrained model is kept frozen and the prompt contains the family name $y^{(i)}$ (Sections~\ref{subsec:prop_encoder} and~\ref{subsec:prop_lora}). In stage~2, which is repeated for each target family, the stage-1 modules are frozen, $\Delta W_{\mathrm{prop}}$ is merged into the UNet weights, and a family LoRA adapter $\Delta W_{\mathrm{fam}}$ is trained on $\mathcal{D}_{\mathrm{tgt}}$, with a rare identifier token [V] in the prompt instead of the family name (Section~\ref{subsec:appearance_lora}). At inference, the properties in a set $\mathcal{S}$ are specified in the target $\mathbf{p}^{\mathrm{tgt}}$, and the remaining ones are set to typical values of the target family. The adapted model generates $N$ candidates with different random seeds, their properties $\mathbf{p}^{(n)}$ are computed by homogenization, and the candidate with the smallest score $s^{(n)}$, i.e., the one closest to the target, is selected (Section~\ref{subsec:selection}).
 
\subsection{FFT-based computational homogenization}
\label{subsec:bg_homog}
 
The effective properties of a heterogeneous material are defined on a representative volume element that is small compared with the macroscopic length scale but large compared with the microstructural features~\cite{hill1963elastic}. For a periodic microstructure, a single periodic cell $\Omega$ serves as the representative volume element. Under a prescribed macroscopic strain $\bar{\boldsymbol{\varepsilon}}$, the displacement is $\mathbf{u}(\boldsymbol{\xi}) = \bar{\boldsymbol{\varepsilon}} \boldsymbol{\xi} + \tilde{\mathbf{u}}(\boldsymbol{\xi})$, where $\boldsymbol{\xi}$ denotes the position in $\Omega$ and the fluctuation $\tilde{\mathbf{u}}$ is periodic on $\Omega$, and the cell problem reads
\begin{equation}
  \nabla \cdot \boldsymbol{\sigma} = \mathbf{0} \ \ \text{in } \Omega,
  \qquad
  \boldsymbol{\sigma} = \mathbb{C}(\boldsymbol{\xi}) :
  \left[ \bar{\boldsymbol{\varepsilon}}
  + \boldsymbol{\varepsilon}(\tilde{\mathbf{u}}) \right],
  \qquad
  \tilde{\mathbf{u}} \ \text{periodic on } \partial\Omega,
  \label{eq:cell_problem}
\end{equation}
where $\mathbb{C}(\boldsymbol{\xi})$ is the local stiffness of the phases and $\boldsymbol{\varepsilon}(\tilde{\mathbf{u}})$ the symmetric gradient of the fluctuation. Because the fluctuation strain has zero average over $\Omega$, the effective stiffness $\mathbb{C}^{*}$ relates the volume averages $\langle \cdot \rangle$ of stress and strain,
\begin{equation}
  \langle \boldsymbol{\sigma} \rangle = \mathbb{C}^{*} :
  \bar{\boldsymbol{\varepsilon}} .
  \label{eq:effective_stiffness}
\end{equation}
For a two-dimensional microstructure in Voigt notation, the three columns of the effective stiffness matrix $\mathbf{C}^{*}$ follow from three load cases, each with a unit macroscopic strain in one of $\bar{\varepsilon}_{xx}$, $\bar{\varepsilon}_{yy}$, and $\bar{\gamma}_{xy}$. The effective compliance $\mathbf{S}^{*} = (\mathbf{C}^{*})^{-1}$ then gives the in-plane engineering constants,
\begin{equation}
  E_x = \frac{1}{S^{*}_{11}}, \qquad
  E_y = \frac{1}{S^{*}_{22}}, \qquad
  G_{xy} = \frac{1}{S^{*}_{33}}, \qquad
  \nu_{xy} = -\frac{S^{*}_{21}}{S^{*}_{11}},
  \label{eq:effective_props}
\end{equation}
from which the components of a property vector $\mathbf{p}$ can be chosen.
 
Fast Fourier Transform (FFT)-based methods solve the cell problem on a regular grid formed by image pixels or voxels, which makes them well suited to image-based microstructures~\cite{schneider2021review}. Moulinec and Suquet~\cite{moulinec1994fast,moulinec1998numerical} reformulated Eq.~\eqref{eq:cell_problem} as a Lippmann--Schwinger equation with respect to a homogeneous reference medium and solved it with a fixed-point scheme, in which the Green operator of the reference medium is applied in Fourier space. Zeman et al.~\cite{zeman2010accelerating} showed that the conjugate gradient method can solve the resulting linear system. Compared with the original fixed-point scheme, this markedly accelerates convergence at high phase contrast. Schneider et al.~\cite{schneider2017fft} combined FFT-based homogenization with microstructures discretized by linear hexahedral finite elements on regular grids. This avoided the spurious oscillations of spectral discretizations and gave convergence that does not depend on the mesh or the phase contrast. Leuschner and Fritzen~\cite{leuschner2018fans} and Ladeck\'{y} et al.~\cite{ladecky2023optimal} formulated the problem directly in terms of nodal displacements on a finite element mesh, with an FFT-based preconditioner built from a homogeneous reference medium.
 
The solver used in this work follows this displacement-based finite element formulation with FFT preconditioning. Each pixel is discretized as a bilinear four-node quadrilateral element with $2 \times 2$ Gauss integration, each phase follows an isotropic two-dimensional constitutive law, and periodicity is imposed on the displacement fluctuation. For each of the three load cases, the resulting linear system for the nodal fluctuations is solved with a matrix-free preconditioned conjugate gradient method. The preconditioner is the inverse of the stiffness operator of a homogeneous reference medium on the same grid. Because this operator is translation-invariant on the periodic grid, it is block-diagonal in Fourier space, and its inverse is applied with FFTs. Since the FFT is used only in the preconditioner, the converged solution is that of a standard finite element model on the same pixel mesh; the reference medium affects only the rate of convergence. For each load case, the volume average of the Gauss-point stresses gives the corresponding column of $\mathbf{C}^{*}$, and the properties follow from Eq.~\eqref{eq:effective_props}.

\subsection{Latent diffusion models}
\label{subsec:bg_ldm}
 
Diffusion models~\cite{sohl2015deep,ho2020denoising} learn a data distribution by reversing a gradual noising process. The forward process adds Gaussian noise to a data sample $\mathbf{x}_0$ in $T$ steps,
\begin{equation}
  q(\mathbf{x}_t \mid \mathbf{x}_{t-1}) =
  \mathcal{N}\!\left(\mathbf{x}_t;\ \sqrt{1-\beta_t}\,\mathbf{x}_{t-1},\
  \beta_t \mathbf{I}\right), \qquad t = 1, \ldots, T,
  \label{eq:forward}
\end{equation}
with a prescribed variance schedule $\beta_1, \ldots, \beta_T$. With $\bar{\alpha}_t = \prod_{t'=1}^{t} (1 - \beta_{t'})$, the noisy sample at any timestep follows directly from $\mathbf{x}_0$,
\begin{equation}
  \mathbf{x}_t = \sqrt{\bar{\alpha}_t}\, \mathbf{x}_0
  + \sqrt{1 - \bar{\alpha}_t}\, \boldsymbol{\epsilon},
  \qquad \boldsymbol{\epsilon} \sim \mathcal{N}(\mathbf{0}, \mathbf{I}),
  \label{eq:forward_closed}
\end{equation}
and $\mathbf{x}_T$ is approximately standard Gaussian for a suitable schedule. The reverse process starts from $\mathbf{x}_T \sim \mathcal{N}(\mathbf{0}, \mathbf{I})$ and removes the noise step by step with learned Gaussian transitions from $\mathbf{x}_t$ to $\mathbf{x}_{t-1}$. Ho et al.~\cite{ho2020denoising} parameterize the mean of these transitions by a network $\boldsymbol{\epsilon}_\theta(\mathbf{x}_t, t)$ that predicts the noise $\boldsymbol{\epsilon}$ in Eq.~\eqref{eq:forward_closed}, and train it by minimizing the mean squared error between $\boldsymbol{\epsilon}$ and $\boldsymbol{\epsilon}_\theta(\mathbf{x}_t, t)$. Sampling with the reverse process requires $T$ evaluations of the network, typically with $T = 1000$~\cite{ho2020denoising}. Solvers for the probability-flow ordinary differential equation associated with the diffusion process, such as DPM-Solver++~\cite{lu2025dpm}, reduce this to a few tens of steps.
 
Latent diffusion models~\cite{rombach2022high} apply the diffusion process in the latent space of a pretrained autoencoder instead of the pixel space, which reduces the computational cost. A variational autoencoder (VAE)~\cite{kingma2014auto} encodes an image $\mathbf{x}$ into a lower-dimensional latent $\mathbf{z}_0 = \mathcal{E}(\mathbf{x})$, and its decoder maps a latent back to an image. The forward process is applied to the latent instead of the image, so that Eq.~\eqref{eq:forward_closed} becomes
\begin{equation}
  \mathbf{z}_t = \sqrt{\bar{\alpha}_t}\, \mathbf{z}_0
  + \sqrt{1 - \bar{\alpha}_t}\, \boldsymbol{\epsilon},
  \qquad \boldsymbol{\epsilon} \sim \mathcal{N}(\mathbf{0}, \mathbf{I}),
  \label{eq:forward_latent}
\end{equation}
and the noise-prediction network receives a condition $\mathbf{c}$ in addition. It is trained with the objective
\begin{equation}
  \mathcal{L}_{\mathrm{LDM}} = \mathbb{E}_{\mathbf{z}_0, \mathbf{c},
  \boldsymbol{\epsilon}, t}
  \left\| \boldsymbol{\epsilon}
  - \boldsymbol{\epsilon}_\theta(\mathbf{z}_t, t, \mathbf{c}) \right\|_2^2 ,
  \label{eq:ldm_loss}
\end{equation}
where $t$ is drawn uniformly from $\{1, \ldots, T\}$.
 
The noise-prediction network is a UNet~\cite{ronneberger2015unet} with an encoder--decoder structure and skip connections. Its blocks combine residual convolutional layers with transformer blocks~\cite{vaswani2017attention}, each of which contains a self-attention and a cross-attention layer. The condition $\mathbf{c}$ is a sequence of tokens of dimension $d_c$, and it enters the UNet only through the cross-attention layers. For text-to-image generation, it is the output $\mathbf{c}_{\mathrm{text}} \in \mathbb{R}^{L \times d_c}$ of a frozen text encoder, such as the CLIP text encoder~\cite{radford2021clip}, for a prompt of $L$ tokens. For image features $\mathbf{X}$, with one row per spatial position, a cross-attention layer computes
\begin{equation}
  \mathrm{Attention}(\mathbf{Q}, \mathbf{K}, \mathbf{V}) =
  \mathrm{softmax}\!\left( \frac{\mathbf{Q}\mathbf{K}^{\top}}{\sqrt{d}} \right)
  \mathbf{V},
  \qquad
  \mathbf{Q} = \mathbf{X} W_q^{\top}, \quad
  \mathbf{K} = \mathbf{c}\, W_k^{\top}, \quad
  \mathbf{V} = \mathbf{c}\, W_v^{\top},
  \label{eq:attention}
\end{equation}
where $d$ is the dimension of the queries and keys. The attention is computed separately in several heads and is followed by an output projection $W_{\mathrm{out}}$. Here and in the following, weight matrices have the shape (output $\times$ input). In the self-attention layers, the keys and values are computed from $\mathbf{X}$ instead of $\mathbf{c}$. Because the keys and values are computed from each condition token separately, the number of condition tokens changes only the width of the attention matrix and not the shape of the output. 
 
\subsection{Low-rank adaptation (LoRA)}
\label{subsec:bg_peft}
 
As described in the introduction, fine-tuning all parameters of a large pretrained model for a new task is costly, and with only a few training images it risks overfitting and losing knowledge acquired during pretraining. PEFT instead trains a small number of additional parameters while the pretrained weights remain frozen~\cite{houlsby2019parameter}. LoRA represents the update of a frozen weight matrix $W \in \mathbb{R}^{d_{\mathrm{out}} \times d_{\mathrm{in}}}$ by a low-rank product,
\begin{equation}
  W' = W + \frac{\alpha}{r}\, B A, \qquad
  B \in \mathbb{R}^{d_{\mathrm{out}} \times r}, \quad
  A \in \mathbb{R}^{r \times d_{\mathrm{in}}},
  \label{eq:lora}
\end{equation}
with rank $r \ll \min(d_{\mathrm{in}}, d_{\mathrm{out}})$ and scaling factor $\alpha$. Only the matrices $A$ and $B$ are trained, i.e., $r(d_{\mathrm{in}} + d_{\mathrm{out}})$ parameters per adapted layer. Because matrix $B$ is initialized to zero, training starts from the pretrained model, and after training, the update can be merged into $W$ with no additional cost at inference. In latent diffusion models, LoRA is commonly applied to the projections of the attention layers in the UNet.
 
Because the pretrained weights are not modified, a LoRA adapter acts as a separate module that can be attached to the model or removed from it as needed. A single pretrained model can thus be shared by many adapters, and switching between tasks only requires replacing the adapter matrices~\cite{hu2022lora}. Adapters with different functions can also be combined in one model. The simplest combination is a weighted linear sum of their updates,
\begin{equation}
  W' = W + \sum_{m=1}^{n_a} \eta_m\, \Delta W_m, \qquad
  \Delta W_m = \frac{\alpha}{r}\, B_m A_m,
  \label{eq:lora_merge}
\end{equation}
where $n_a$ is the number of adapters and $\eta_m$ are scaling coefficients; for $\eta_m = 1$, the updates are simply added. Adding the weight updates of models fine-tuned on different tasks has been shown to combine their abilities in one model~\cite{ilharco2023editing}. In text-to-image diffusion models, LCM-LoRA~\cite{luo2023lcm}, an adapter that reduces the number of sampling steps, has been combined with style adapters through Eq.~\eqref{eq:lora_merge}, which yields a model that generates images in the learned style with a few sampling steps without further training. Similarly, adapters learned for a subject and for a style have been merged to generate the subject in that style~\cite{shah2024ziplora}, and adapters learned for several concepts have been merged into one model that generates them together~\cite{gu2023mix}.
 
Several methods adapt pretrained text-to-image models to new concepts from a few images. DreamBooth~\cite{ruiz2023dreambooth} fine-tunes the model on a few images of a subject that are paired with a prompt containing a rare identifier token, denoted [V], so that the identifier becomes bound to the subject. When DreamBooth is combined with LoRA, only the adapter is trained. Textual Inversion~\cite{gal2023} keeps the model frozen and learns a new word embedding in the input space of the text encoder. IP-Adapter~\cite{ye2023} encodes image features into additional condition tokens that are read through a separate set of cross-attention layers. These methods introduce new conditions through the text-conditioning pathway of a pretrained model. 
 
\subsection{Property encoder and classifier-free guidance}
\label{subsec:prop_encoder}\label{subsec:bg_cfg}
 
\begin{figure}[htbp]
  \centering
  \includegraphics[width=\textwidth]{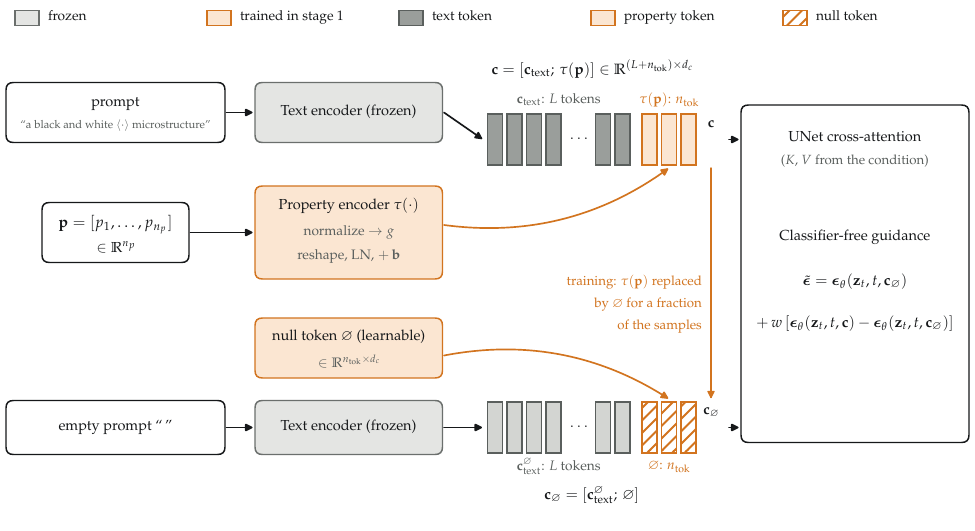}
  \caption{Property conditioning and null condition. The property encoder $\tau(\cdot)$ maps the property vector $\mathbf{p}$ to $n_{\mathrm{tok}}$ property tokens, which are appended to the $L$ text tokens to form the condition $\mathbf{c}$ (top). In the null condition $\mathbf{c}_{\varnothing}$, the text tokens are those of the empty prompt, and the property tokens are replaced by the learnable null token $\varnothing$ (bottom). Both sequences are read by the cross-attention layers of the UNet, and the two noise predictions are combined by classifier-free guidance, Eq.~\eqref{eq:cfg}. During training, $\tau(\mathbf{p})$ is replaced by $\varnothing$ for a fraction of the samples.}
  \label{fig:prop_tokens}
\end{figure}
 
Pretrained text-to-image models receive their condition as a sequence of token embeddings. To condition such a model on physical properties, a property encoder $\tau(\cdot)$ maps a property vector $\mathbf{p} \in \mathbb{R}^{n_p}$ to $n_{\mathrm{tok}}$ property tokens of the same dimension $d_c$ as the text tokens (Fig.~\ref{fig:prop_tokens}). Each property is first normalized to a common interval, which gives the normalized vector $\hat{\mathbf{p}}$. A network $g$, which consists of a feature expansion and a multilayer perceptron (MLP), maps $\hat{\mathbf{p}}$ to $n_{\mathrm{tok}} d_c$ outputs, which are reshaped into $n_{\mathrm{tok}}$ tokens. Each token is normalized by a layer normalization (LN), and a learnable bias is added to each token slot:
\begin{equation}
  \tau(\mathbf{p}) = \mathrm{LN}\!\left(\mathrm{reshape}_{n_{\mathrm{tok}}\times d_c}\, g(\hat{\mathbf{p}})\right) + \mathbf{b}
  \in \mathbb{R}^{n_{\mathrm{tok}}\times d_c},
  \label{eq:prop_encoder}
\end{equation}
where $\mathbf{b} \in \mathbb{R}^{n_{\mathrm{tok}}\times d_c}$ is the per-token bias. The layer normalization brings the property tokens to the same scale as the text tokens. Because the properties are encoded jointly, no token corresponds to an individual property; the tokens differ because the output of $g$ is split into separate segments, and $\mathbf{b}$ acts only as an input-independent offset for each token slot. 
 
The property tokens are appended to the $L$ text tokens $\mathbf{c}_{\mathrm{text}}$ of the prompt, and the resulting sequence
\begin{equation}
  \mathbf{c} = \left[\mathbf{c}_{\mathrm{text}};\, \tau(\mathbf{p})\right]
  \in \mathbb{R}^{(L + n_{\mathrm{tok}})\times d_c}
  \label{eq:condition}
\end{equation}
enters the UNet as keys and values in every cross-attention layer (Eq.~\eqref{eq:attention}). This requires no change to the architecture or the pretrained weights of the UNet, for three reasons. First, the keys and values are computed from each condition token separately with the same projections $W_k$ and $W_v$, so that additional tokens change only the width of the attention matrix and not the shape of its output. The cross-attention conditioning of latent diffusion models was designed for condition sequences of arbitrary length~\cite{rombach2022high}; a fixed sequence length of the text encoder, if any, is a limit of the tokenizer and not of the UNet (Appendix~\ref{app:cross_attn}). Second, attention without positional encodings does not depend on the order of the key--value pairs~\cite{vaswani2017attention}: each token contributes one key--value pair, and the output is a weighted sum over all pairs. The text tokens carry word-order information because the text encoder adds positional embeddings internally, whereas the property tokens, which are appended after the text encoder, are distinguished only by their values. Third, extending the key--value sequence of a frozen transformer with additional tokens is an established way to provide it with new information. Prefix-tuning prepends trainable vectors to the keys and values of every layer~\cite{li2021prefix}, prompt tuning prepends trainable tokens to the input~\cite{lester2021power}, and Bastek and Kochmann~\cite{bastek2023inverse} condition a diffusion model on a stress--strain response by embedding each stress value as a token that is read through cross-attention. Unlike Textual Inversion and IP-Adapter that are mentioned in Section~\ref{subsec:bg_peft}, the property tokens are appended to the output of the text encoder and are read by the existing cross-attention layers, which are adapted by the property LoRA adapter.
 
Classifier-free guidance~\cite{ho2022classifier} strengthens the influence of the condition at sampling time. It requires the network to predict the noise both with the condition $\mathbf{c}$ and with a null condition $\mathbf{c}_{\varnothing}$ that carries no condition information. During sampling, the two predictions are combined as
\begin{equation}
  \tilde{\boldsymbol{\epsilon}} =
  \boldsymbol{\epsilon}_\theta(\mathbf{z}_t, t, \mathbf{c}_{\varnothing})
  + w \left[ \boldsymbol{\epsilon}_\theta(\mathbf{z}_t, t, \mathbf{c})
  - \boldsymbol{\epsilon}_\theta(\mathbf{z}_t, t, \mathbf{c}_{\varnothing}) \right],
  \label{eq:cfg}
\end{equation}
where $w$ is the guidance scale. For $w = 1$, the conditional prediction is recovered; $w > 1$ increases the adherence to the condition at the expense of sample diversity. For the property part of the condition, the absence of information is represented by a learnable null token $\varnothing \in \mathbb{R}^{n_{\mathrm{tok}}\times d_c}$, which takes the place of $\tau(\mathbf{p})$, in the same way as the learned null embedding of class-conditional diffusion models~\cite{peebles2023scalable}. Together with the embedding $\mathbf{c}_{\mathrm{text}}^{\varnothing}$ of the empty prompt, it forms the null condition
\begin{equation}
  \mathbf{c}_{\varnothing} = \left[\mathbf{c}_{\mathrm{text}}^{\varnothing};\, \varnothing\right]
  \in \mathbb{R}^{(L + n_{\mathrm{tok}})\times d_c},
  \label{eq:null_condition}
\end{equation}
which has the same length as $\mathbf{c}$ (Fig.~\ref{fig:prop_tokens}). Because both parts of the condition are replaced, the guidance strengthens the text condition and the property condition together. A learnable token, rather than a fixed vector such as zeros, lets the model learn the representation that corresponds to the absence of property information.

The property encoder and the null token are trained in stage~1 together with the property LoRA adapter (Section~\ref{subsec:prop_lora}), using only the denoising loss of Eq.~\eqref{eq:ldm_loss} with the condition of Eq.~\eqref{eq:condition}; no loss on the properties themselves is used. During training, $\tau(\mathbf{p})$ is replaced by $\varnothing$ for a fixed fraction of the samples, so that the same network learns the noise prediction with and without property information, as required by Eq.~\eqref{eq:cfg}. 
\subsection{Two-stage adaptation}
\label{subsec:two_stage}

A new microstructure family is typically represented by only a small number of images. Such a set provides only limited information on how the effective properties depend on the microstructure, whereas labeled microstructures of other families can be available in large numbers. The adaptation is therefore divided into two stages (Fig.~\ref{fig:workflow}a,b). In stage~1, the property conditioning is learned once from the source families and is then reused, unchanged, for every target family. In stage~2, the appearance of a target family is learned from its $k$ images. In both stages, the pretrained UNet, the VAE, and the text encoder remain frozen, and the trainable LoRA adapters are attached to the query, key, value, and output projections, $W_q$, $W_k$, $W_v$, and $W_{\mathrm{out}}$, of all self- and cross-attention layers of the UNet.

\subsubsection{Stage 1: property conditioning}
\label{subsec:prop_lora}

Stage~1 trains the property encoder $\tau(\cdot)$, the null token $\varnothing$, and the property LoRA adapter $\Delta W_{\mathrm{prop}}$ on $\mathcal{D}_{\mathrm{src}}$. Each sample is paired with the prompt ``a black and white $\langle$family$\rangle$ microstructure'', where $\langle$family$\rangle$ is the family name $y^{(i)}$ of the sample. The text prompt separates appearance from properties: the family name indicates the family to which a structure belongs, so that the property tokens need to encode only the features that vary with the properties within a family, such as the fraction and the arrangement of the stiff phase.
 
The pairs $(\mathbf{x}^{(i)}, \mathbf{p}^{(i)})$ must remain physically consistent under data augmentation. Only transformations whose effect on the effective properties is known exactly are therefore used. For a periodic microstructure on a square grid of pixels, these are the symmetry operations of the square and periodic translations. The symmetry operations of the square are the rotations by $0^\circ$, $90^\circ$, $180^\circ$, and $270^\circ$, each with or without a reflection; these eight operations form the dihedral group, denoted by $D_4$. An operation of $D_4$ rotates or reflects the microstructure and transforms its effective stiffness tensor $\mathbb{C}^{*}$ (Section~\ref{subsec:bg_homog}) in the same way, so that the property vector of the transformed image follows exactly from that of the original image. A rotation by $90^\circ$, for example, interchanges the two in-plane directions and hence the properties associated with them. A periodic translation shifts the microstructure within its periodic cell. It represents the same periodic material and therefore leaves the effective properties unchanged. Translations are applied as circular shifts of the latents, which correspond to periodic shifts of the image by multiples of the downsampling factor of the autoencoder. The invariance of the properties holds exactly for the shifted image, whereas the shifted latent only approximates the encoding of that image, because the VAE is not exactly shift-equivariant. Generic image augmentations, such as cropping or rescaling, would change the effective properties and are therefore not used.
 
The trainable parameters are optimized with the objective of Eq.~\eqref{eq:ldm_loss}, with the condition $\mathbf{c}$ of Eq.~\eqref{eq:condition}, in which $\tau(\mathbf{p})$ is replaced by $\varnothing$ for a fixed fraction of the samples (Section~\ref{subsec:prop_encoder}). The noisy latent $\mathbf{z}_t$ is obtained from Eq.~\eqref{eq:forward_latent} with the noise schedule of the pretrained model. In addition, offset noise~\cite{guttenberg2023offset} is used: the Gaussian noise $\boldsymbol{\epsilon}$ in Eqs.~\eqref{eq:forward_latent} and~\eqref{eq:ldm_loss} is replaced by $\boldsymbol{\epsilon} + \lambda\,\boldsymbol{\delta}$. Here, $\boldsymbol{\delta}$ has the same shape as the latent and contains, for each latent channel, a single value drawn from the standard normal distribution, which is repeated at all spatial positions of that channel; $\lambda$ is a small, fixed offset strength. With $\boldsymbol{\epsilon}$ alone, the spatial mean of the noise in every channel is close to zero at every timestep. As discussed by Guttenberg~\cite{guttenberg2023offset}, this makes it difficult for the model to change the mean intensity of an image, and the outputs are biased toward a medium gray level. For a binary microstructure, the mean gray level is the volume fraction of the stiff phase, so that this bias directly limits the attainable volume fractions. The term $\lambda\,\boldsymbol{\delta}$ shifts the mean of each channel by a random amount and thus allows the model to learn the mean intensity, and hence the volume fraction. After training, the update $\Delta W_{\mathrm{prop}}$, which has the form of Eq.~\eqref{eq:lora}, is merged into the UNet weights and frozen, together with $\tau(\cdot)$ and $\varnothing$.

\subsubsection{Stage 2: family appearance}
\label{subsec:appearance_lora}

Stage~2 adapts the model to the target family. It starts from the model obtained in stage~1, i.e., from the UNet weights $W + \Delta W_{\mathrm{prop}}$ together with $\tau(\cdot)$ and $\varnothing$, all of which remain frozen. Only the family LoRA adapter $\Delta W_{\mathrm{fam}}$ is trained, once for each target family, on the $k$ images of $\mathcal{D}_{\mathrm{tgt}}$ with the same augmentation as in stage~1. Each sample is paired with the prompt ``a black and white [V] microstructure'', where [V] is a rare identifier token, as in DreamBooth~\cite{ruiz2023dreambooth}. In contrast to stage~1, the prompt contains no family name, and the identifier becomes bound to the appearance of the target family during training. The objective, including the offset noise, is the same as in stage~1.

The property vector $\mathbf{p}^{(i)}$ of each target image is also supplied through the frozen property encoder, and, as in stage~1, $\tau(\mathbf{p}^{(i)})$ is replaced by $\varnothing$ for a fixed fraction of the samples, while the text is kept. In stage~2, the property condition is therefore an input of the model and not a training target. It is retained for two reasons. First, it confines the family LoRA adapter to the appearance of the family. Because the matrix $B$ of a LoRA adapter is initialized to zero, training starts from the stage-1 model, which reads the property tokens of each image and accounts for the part of the image that is determined by its properties, such as the fraction and the arrangement of the stiff phase. The update $\Delta W_{\mathrm{fam}}$ is then driven by the remaining part of the denoising error, which is mainly associated with the morphology of the family that the stage-1 model has not seen, and it therefore learns what the properties do not explain. Without the property condition, all $k$ images would share the same condition, and the adapter would have to account for their differences in stiff-phase fraction by itself. It would tend to learn their average and, at inference, pull the generated structures toward the average of the training images. Second, the training conditions match those at inference, where the condition always contains property tokens. Because $\Delta W_{\mathrm{fam}}$ also modifies the projections $W_k$ and $W_v$ of the cross-attention layers, it changes how the property tokens are read. Training with the property tokens present constrains this effect.

\subsubsection{Combination of the two adapters}
\label{subsec:lora_merge}

Before stage~2, the property LoRA adapter is merged into the UNet weights with unit scale. The family LoRA adapter is attached to the same layers, so that each adapted layer becomes
\begin{equation}
  W' = W + \Delta W_{\mathrm{prop}} + \Delta W_{\mathrm{fam}},
  \label{eq:family_lora}
\end{equation}
where $\Delta W_{\mathrm{fam}}$ has the form of Eq.~\eqref{eq:lora}. Equation~\eqref{eq:family_lora} is the linear combination of Eq.~\eqref{eq:lora_merge} with $n_a = 2$ adapters and unit coefficients, $\eta_1 = \eta_2 = 1$, and the same weights are used at inference. Such a combination is not free of interference. The updates act on the same weights, and when adapters are trained independently and then merged, the crosstalk between them can reduce the fidelity of each concept~\cite{po2024orthogonal,shah2024ziplora}. This interference grows with the number of combined adapters. When the weights of several LoRA adapters are merged, the quality of the generated images decreases as more adapters are added~\cite{zhong2024multi}, and merging several fine-tuned models in general leads to large performance drops~\cite{yadav2023ties}. In the present approach, only two adapters are combined, and the second is not trained independently of the first. $\Delta W_{\mathrm{fam}}$ is optimized on top of the merged $\Delta W_{\mathrm{prop}}$ and with the property tokens present. This limits the interference between the two adapters but does not remove it.

\subsection{Conditional generation and best-of-$N$ selection}
\label{subsec:selection}\label{sec:selection}

After the two training stages, the model with the weights of Eq.~\eqref{eq:family_lora} generates microstructures of the target family with prescribed properties, and no parameters are updated. For each target, several candidates are generated, and the candidate whose computed properties best match the target is selected.

The condition is that of Eq.~\eqref{eq:condition}, with the prompt ``a black and white [V] microstructure'' and with $\mathbf{p}$ replaced by a target property vector $\mathbf{p}^{\mathrm{tgt}} \in \mathbb{R}^{n_p}$, whose property tokens $\tau(\mathbf{p}^{\mathrm{tgt}})$ are computed by the frozen property encoder. Let $\mathcal{S} \subseteq \{1, \ldots, n_p\}$ denote the set of specified properties. Because the property encoder encodes all properties jointly, a value is required for each of them. When only some properties are specified, the remaining components of $\mathbf{p}^{\mathrm{tgt}}$ are set to typical values of the target family. Because the properties within a family are correlated, the typical values are made to depend on the specified ones. They are obtained by least-squares regression on the $k$ labeled images of $\mathcal{D}_{\mathrm{tgt}}$. Each unspecified property is fitted as a linear function of the specified properties, with moduli taken in logarithmic form and dimensionless properties without transformation, and the fitted relation is evaluated at the specified components $p_j^{\mathrm{tgt}}$, $j \in \mathcal{S}$.

For each target, $N$ candidates are generated with the same condition, starting from different initial latents $\mathbf{z}_T \sim \mathcal{N}(\mathbf{0}, \mathbf{I})$. Sampling uses DPM-Solver++, which requires far fewer network evaluations than the $T$ steps of the reverse process (Section~\ref{subsec:bg_ldm}), together with classifier-free guidance (Eq.~\eqref{eq:cfg}), in which the unconditional branch uses the null condition $\mathbf{c}_{\varnothing}$ of Eq.~\eqref{eq:null_condition}. Each generated latent is decoded by the VAE, mapped back to the resolution of the microstructure images, and thresholded to obtain a two-phase microstructure $\mathbf{x}^{(n)}$, $n = 1, \ldots, N$.

The effective properties of each candidate, $\mathbf{p}^{(n)} = \mathcal{H}(\mathbf{x}^{(n)})$, are then computed by homogenization (Eq.~\eqref{eq:homog_map}). The error in property $j$ is measured by the absolute log ratio $|\ln(p_j^{(n)}/p_j^{\mathrm{tgt}})|$, which assumes positive property values, and each candidate receives the score
\begin{equation}
  s^{(n)} = \frac{1}{|\mathcal{S}|} \sum_{j \in \mathcal{S}}
  \left| \ln \frac{p_j^{(n)}}{p_j^{\mathrm{tgt}}} \right|,
  \qquad
  n^{*} = \arg\min_{n \in \{1, \ldots, N\}} s^{(n)} .
  \label{eq:selection}
\end{equation}
where $|\mathcal{S}|$ denotes the number of specified properties. The candidate $n^{*}$ with the smallest score is returned. The absolute log ratio measures the relative deviation and treats an overestimation and an underestimation by the same factor equally, so that moduli of different magnitudes and dimensionless properties can be combined in one score. The set $\mathcal{S}$ determines the selection mode. When a single property is specified, $\mathcal{S} = \{j\}$, the score reduces to the error of this property, $s^{(n)} = |\ln(p_j^{(n)}/p_j^{\mathrm{tgt}})|$, and the selection depends on it alone; the other properties, which are set to typical values, are neither scored nor constrained by the selection. When several properties are specified, the score is the mean of their errors, so that all specified properties contribute with equal weight, and a candidate that matches all of them closely is preferred to one that matches a single property exactly and deviates in the others. The selection uses only the computed properties and not the appearance of the candidates. Candidates generated for the same condition differ in the arrangement and connectivity of the phases, which affect the effective properties, and the selection makes use of this variation. The number of candidates $N$ trades accuracy against cost, since each candidate requires one sampling run and one homogenization.

\section{Implementation and examples}
\label{sec:implementation}

\subsection{Dataset and FFT-based homogenization solver}
\label{subsec:dataset}

\begin{figure}[htbp]
  \centering
  \includegraphics[width=\textwidth]{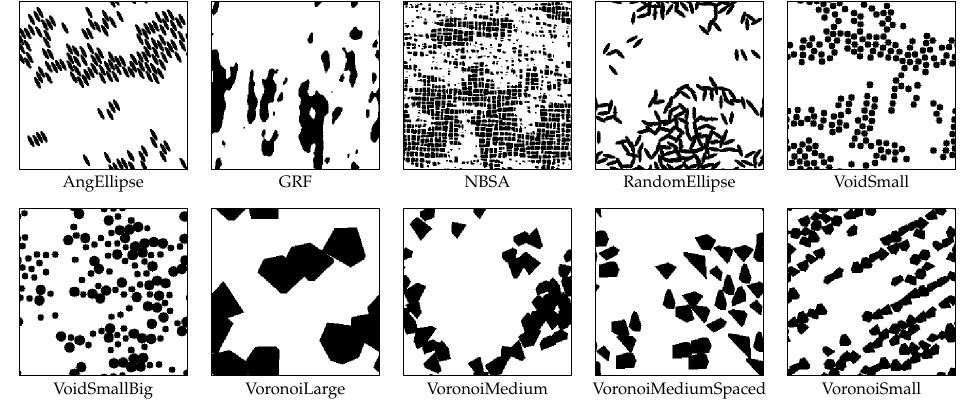}
  \caption{One representative microstructure of each of the ten MICRO2D families. Black: stiff phase (100~GPa); white: compliant phase (1~GPa). Each image is a periodic $256 \times 256$ unit cell.}
  \label{fig:micro2d}
\end{figure}

The proposed framework is demonstrated on the MICRO2D dataset~\cite{robertson2024micro2d}. MICRO2D contains 87{,}379 two-phase microstructures, each represented as a periodic $256 \times 256$ binary image, which are grouped into ten morphological classes: AngEllipse, GRF, NBSA, RandomEllipse, VoidSmall, VoidSmallBig, VoronoiLarge, VoronoiMedium, VoronoiMediumSpaced, and VoronoiSmall (Fig.~\ref{fig:micro2d}). Each class is treated as one microstructure family. For every microstructure, the dataset reports effective elastic and thermal properties for six sets of constituent properties, which differ in the stiffness contrast between the two phases. Only the elastic properties of one set are used in this work. In this set, pixels with value~1 (black) represent a stiff phase with a Young's modulus of 100~GPa, and pixels with value~0 (white) represent a compliant phase with a Young's modulus of 1~GPa. Both phases are linear elastic and isotropic, with a Poisson's ratio of 0.3, and the problem is two-dimensional under plane stress. Details of the dataset are given in Appendix~\ref{app:dataset}.

Of the elastic properties reported by the dataset, $E_x$, $E_y$, $\nu_{xy}$, and $G_{xy}$, the four material property constants of Eq.~\eqref{eq:effective_props} form the property vector
\begin{equation}
  \mathbf{p} = \left[ E_x,\; E_y,\; \nu_{xy},\; G_{xy} \right],
  \label{eq:property_vector}
\end{equation}
so that $n_p = 4$. All moduli are given in GPa.

The target family is selected as VoronoiMedium. The source dataset $\mathcal{D}_{\mathrm{src}}$ consists of the other nine classes. From each class, $M$=1{,}000 microstructures are drawn at random, which gives 9{,}000 labeled microstructures, and the family name $y^{(i)}$ is the class name. The target dataset $\mathcal{D}_{\mathrm{tgt}}$ consists of $k = 20$ VoronoiMedium microstructures, together with their property vectors. The remaining VoronoiMedium microstructures will be used only for evaluation. When another class serves as the target family, $\mathcal{D}_{\mathrm{src}}$ is drawn in the same way from the remaining nine classes, and $\mathcal{D}_{\mathrm{tgt}}$ from the new target class.

The effective properties are computed with a solver that implements the formulation in PyTorch. Each pixel is one bilinear quadrilateral element with $2 \times 2$ Gauss integration, which is the same discretization as the CPS4 element of Abaqus used to compute the dataset labels. The reference medium of the preconditioner has a Young's modulus of 50.5~GPa, the arithmetic mean of the two phase moduli, and a Poisson's ratio of 0.3. The iterations stop when the relative residual falls below $10^{-6}$, or after at most 500 iterations. All computations are carried out in single precision (float32). The best-of-$N$ selection (Section~\ref{subsec:selection}) requires $N$ solves for each target, which would be impractical with a commercial finite element package at the scale of the present experiments. Compared with the given labels of 1{,}000 MICRO2D microstructures, the solver reproduces all four properties with a maximum relative error of $5.3 \times 10^{-6}$. Details of the validation examples are also available in Appendix~\ref{app:dataset}.

\subsection{Property LoRA adapter and encoder training}
\label{subsec:impl_stage1}

\begin{figure}[htbp]
  \centering
  \includegraphics[width=\textwidth]{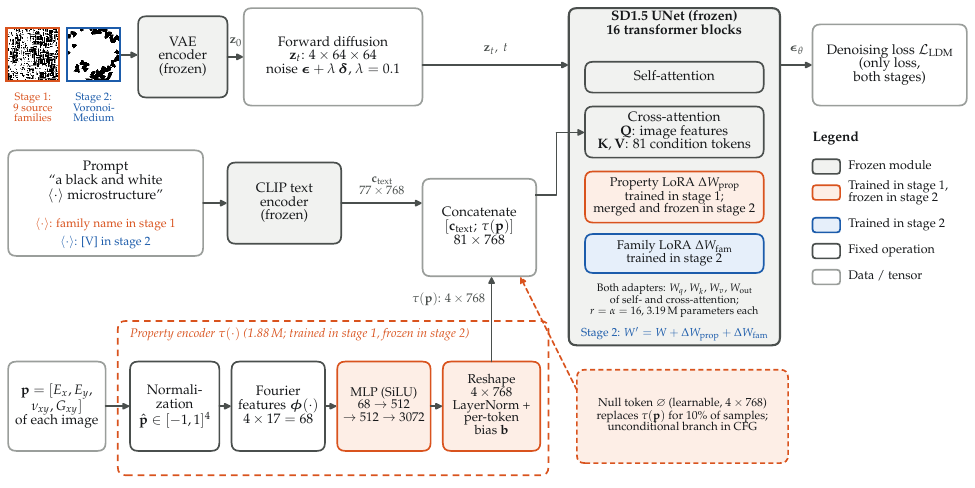}
  \caption{Implementation of the two training stages. Stage~1 (orange) trains the property encoder $\tau(\cdot)$, the null token $\varnothing$, and the property LoRA adapter $\Delta W_{\mathrm{prop}}$ on the nine source families, with the family name in the prompt. Stage~2 (blue) trains only the family LoRA adapter $\Delta W_{\mathrm{fam}}$ on the $k = 20$ images of VoronoiMedium, with the identifier [V] in the prompt; the stage-1 modules are frozen, and $\Delta W_{\mathrm{prop}}$ is merged into the UNet weights. In both stages, the property vector $\mathbf{p}$ of each training image enters through cross-attention.}
  \label{fig:two_stage}
\end{figure}

The framework is implemented with Stable Diffusion~1.5~\cite{rombach2022high}. Its VAE maps a $512 \times 512$ image to a latent of size $4 \times 64 \times 64$, and its CLIP text encoder~\cite{radford2021clip} produces $L = 77$ text tokens of dimension $d_c = 768$. The UNet contains 16 transformer blocks, each with one self-attention and one cross-attention layer. Fig.~\ref{fig:two_stage} shows the implementation of both training stages.

In the property encoder of Eq.~\eqref{eq:prop_encoder}, the moduli are normalized on a logarithmic scale between bounds that hold for any microstructure of the dataset. Because the two phases have the same Poisson's ratio, their stiffness tensors differ only by the ratio of their Young's moduli. The effective stiffness $\mathbb{C}^{*}$ is bounded by the Voigt and Reuss estimates~\cite{hill1963elastic}, which in turn lie between the stiffness tensors of the two phases. Consequently, $E_x$ and $E_y$ lie between the Young's moduli of the phases, 1 and 100~GPa, and $G_{xy}$ lies between their shear moduli, approximately 0.385 and 38.5~GPa. With these bounds, denoted by $p_j^{\min}$ and $p_j^{\max}$, each modulus is normalized as
\begin{equation}
  \hat{p}_j = 2\,\frac{\ln p_j - \ln p_j^{\min}}{\ln p_j^{\max} - \ln p_j^{\min}} - 1 ,
  \label{eq:log_norm}
\end{equation}
which maps it to $[-1, 1]$. A logarithmic scale is used because the moduli span two orders of magnitude; on this scale, equal relative changes in a modulus produce equal changes in the normalized value. The Poisson's ratio $\nu_{xy}$ is mapped linearly from $[0, 0.5]$ to $[-1, 1]$. Each normalized property $\hat{p}_j$ is then expanded with Fourier features~\cite{tancik2020fourier},
\begin{equation}
  \boldsymbol{\phi}(\hat{p}_j) = \left[\, \hat{p}_j,\ \sin(2^{0}\pi \hat{p}_j),\ \cos(2^{0}\pi \hat{p}_j),\ \ldots,\
  \sin(2^{7}\pi \hat{p}_j),\ \cos(2^{7}\pi \hat{p}_j) \,\right] \in \mathbb{R}^{17},
  \label{eq:fourier}
\end{equation}
and the four expansions are concatenated into a 68-dimensional vector. The Fourier features counteract the tendency of an MLP to learn smooth functions of low-dimensional inputs, which would make nearby property values hard to distinguish~\cite{tancik2020fourier}. Together with an MLP with SiLU activations and layer sizes $68 \to 512 \to 512 \to 3072$, they form the network $g$ of Eq.~\eqref{eq:prop_encoder}. The 3072 outputs are reshaped into $n_{\mathrm{tok}} = 4$ tokens of dimension 768, so that the condition of Eq.~\eqref{eq:condition} consists of $77 + 4 = 81$ tokens; the shapes of the cross-attention computations are listed in Appendix~\ref{app:cross_attn}. The property encoder has approximately $1.88$~million parameters. The null token $\varnothing \in \mathbb{R}^{4 \times 768}$ replaces $\tau(\mathbf{p})$ for $10\%$ of the training samples.

The property LoRA adapter is attached to the projections $W_q$, $W_k$, $W_v$, and $W_{\mathrm{out}}$ of the self- and cross-attention layers in all 16 transformer blocks, i.e., to 128 linear layers, with $r = \alpha = 16$. It has $3{,}188{,}736$ trainable parameters, $0.37\%$ of the parameters of the UNet.

\begin{figure}[htbp]
  \centering
  \includegraphics[width=\textwidth]{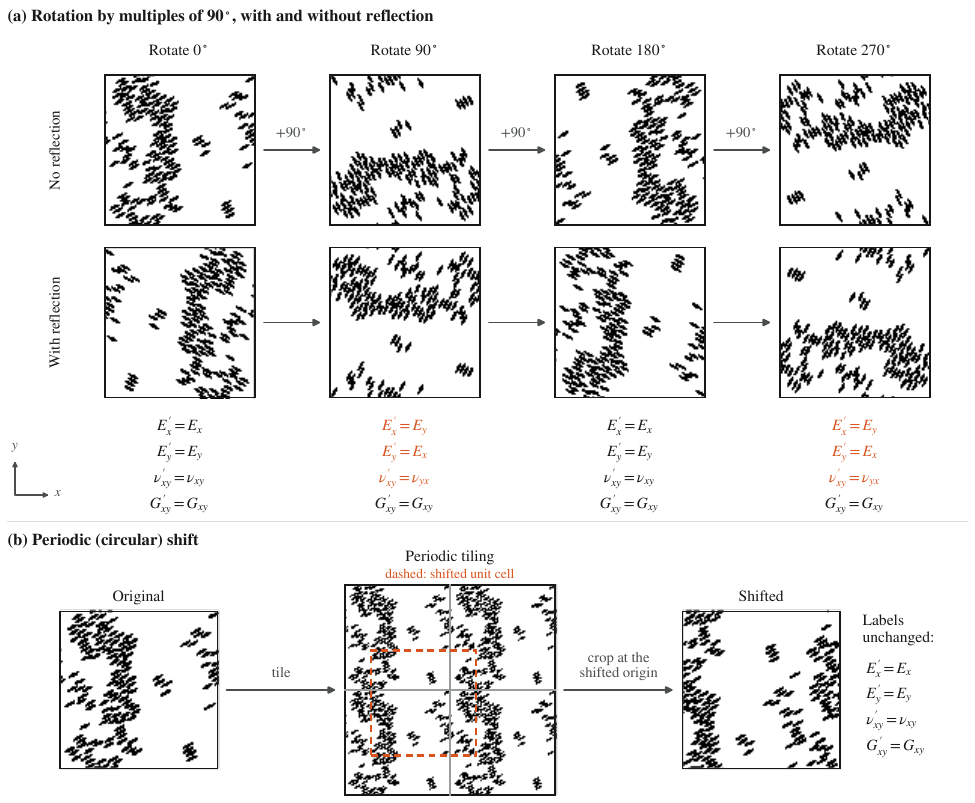}
  \caption{Label-exact data augmentation for stage-1 training, illustrated with an AngEllipse microstructure (black: stiff phase; white: compliant phase). (a) Rotations by $0^\circ$, $90^\circ$, $180^\circ$, and $270^\circ$ (counter-clockwise), without (top row) and with (bottom row) a reflection about the vertical axis. The transformed labels $E_x'$, $E_y'$, $\nu_{xy}'$, and $G_{xy}'$ are given below each column in terms of the original labels; entries that change are highlighted. (b) Periodic shift. A unit cell with a shifted origin (dashed) is cut from the periodic tiling of the original microstructure; its labels are unchanged.}
  \label{fig:augmentation}
\end{figure}

Stage~1 uses the source dataset $\mathcal{D}_{\mathrm{src}}$ of Section~\ref{subsec:dataset}, with the MICRO2D class name as the family name in the prompt. Each image is upsampled from $256 \times 256$ to $512 \times 512$, the native resolution of Stable Diffusion~1.5, by nearest-neighbor interpolation, which keeps the image binary and leaves its geometry unchanged. The image is then scaled to $[-1, 1]$ and encoded once by the frozen VAE, and the latent is cached. The eight operations of $D_4$ are applied before encoding, and each transformed image is encoded and cached separately, which gives $9{,}000 \times 8 = 72{,}000$ training samples. For the property vector, the four operations that contain a rotation by $90^\circ$ or $270^\circ$, with or without a reflection, interchange $E_x$ and $E_y$ and replace $\nu_{xy}$ by $\nu_{yx}$, whereas the other four operations leave all four properties unchanged; $G_{xy}$ is unchanged in all eight cases (Fig.~\ref{fig:augmentation}a). Periodic translations are applied during training as random circular shifts of the cached latents. Because the VAE reduces the resolution by a factor of 8, a shift of the latent corresponds to a periodic shift of the image by a multiple of 8 pixels (Fig.~\ref{fig:augmentation}b). The label invariance holds exactly for the shifted image, whereas the shifted latent only approximates the encoding of that image, because the VAE is not exactly shift-equivariant.

Stage~1 is trained with the objective of Eq.~\eqref{eq:ldm_loss} and offset noise with $\lambda = 0.1$ for $10{,}000$ steps with a batch size of 8. The remaining hyperparameters are listed in Table~\ref{tab:hyperparams} (Appendix~\ref{app:impl}).

\subsection{Family appearance LoRA adapter training}
\label{subsec:impl_stage2}

Stage~2 uses the target dataset $\mathcal{D}_{\mathrm{tgt}}$ of Section~\ref{subsec:dataset}, whose $k = 20$ VoronoiMedium images are drawn at random. The images are preprocessed and augmented as in stage~1. The eight operations of $D_4$ give 160 training samples, and a random circular shift is applied to the latent of each sample at every training step. Each sample is paired with the prompt ``a black and white [V] microstructure'', where the rare token ``sks'' serves as the identifier [V]. As in stage~1, $\tau(\mathbf{p}^{(i)})$ is replaced by the null token $\varnothing$ for $10\%$ of the training samples.

The family LoRA adapter is attached to the same 128 linear layers as the property LoRA adapter, with the same rank and scaling factor, $r = \alpha = 16$, and therefore also has $3{,}188{,}736$ trainable parameters. It is trained with the objective of Eq.~\eqref{eq:ldm_loss} and offset noise with $\lambda = 0.1$ for $3{,}000$ steps with a batch size of 4, i.e., on $12{,}000$ samples, or about 75 passes over the 160 augmented samples. The remaining hyperparameters are listed in Table~\ref{tab:hyperparams} (Appendix~\ref{app:impl}).

\subsection{Conditional generation, selection and evaluation}
\label{subsec:impl_generation}

For each target, $N = 8$ candidates are generated with the random seeds 0 to 7, which determine the initial latents $\mathbf{z}_T$. Sampling uses the multistep DPM-Solver++ with 30 steps and classifier-free guidance with $w = 3$. Each generated latent is decoded by the VAE into a $512 \times 512$ image, which is reduced to $256 \times 256$ by area averaging and thresholded at 0.5 to obtain the binary microstructure $\mathbf{x}^{(n)}$. Its properties $\mathbf{p}^{(n)}$ are computed with the solver of Section~\ref{subsec:dataset}.

\begin{figure}[htbp]
  \centering
  \includegraphics[width=\textwidth]{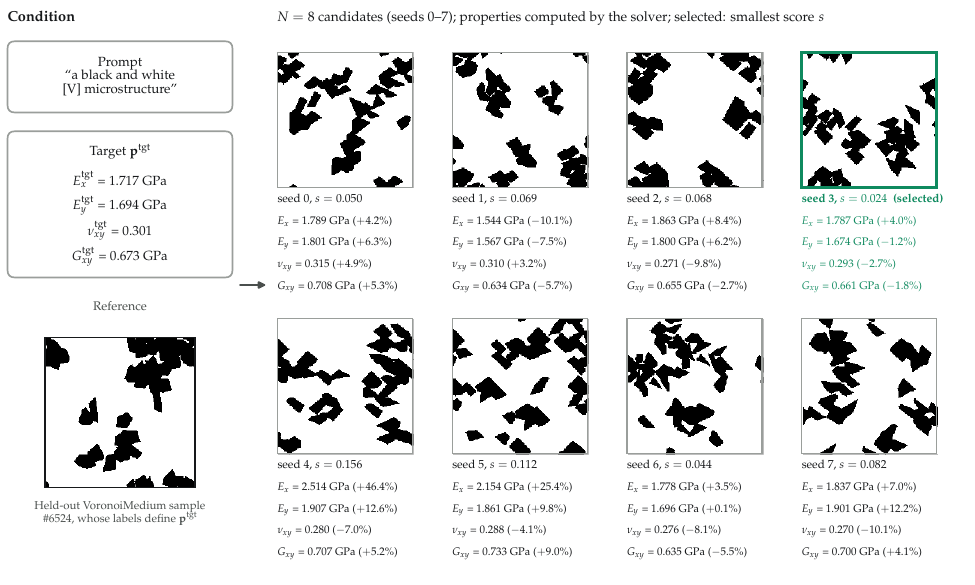}
  \caption{Example of conditional generation and best-of-$N$ selection in the full mode. The target $\mathbf{p}^{\mathrm{tgt}} = [E_x^{\mathrm{tgt}}, E_y^{\mathrm{tgt}}, \nu_{xy}^{\mathrm{tgt}}, G_{xy}^{\mathrm{tgt}}] = [1.717~\mathrm{GPa},\ 1.694~\mathrm{GPa},\ 0.301,\ 0.673~\mathrm{GPa}]$ is taken from a held-out VoronoiMedium sample (\#6524, bottom left), which is shown for reference only and is not used in generation. Eight candidates are generated with the same condition and random seeds 0--7. Below each candidate, the properties computed by the solver are given with their relative deviations from the target, together with the score $s$ of Eq.~\eqref{eq:selection}. The candidate with the smallest score (seed~3, $s = 0.024$, highlighted) is selected; its four properties deviate from the target by at most $4.0\%$.}
  \label{fig:selection}
\end{figure}

Two selection modes are used in this work for demonstration. The first is the $E_x$-only mode, where only $E_x$ is specified, $\mathcal{S} = \{1\}$, and the candidates are scored by $E_x$ alone. The typical values of the other three properties are obtained by fitting $\ln E_y$, $\ln G_{xy}$, and $\nu_{xy}$ as linear functions of $\ln E_x$ by least squares on the $k = 20$ images of $\mathcal{D}_{\mathrm{tgt}}$ and their dihedral transformations; Appendix~\ref{app:typical} compares this regression with constant typical values. The second is the full mode, where all four properties are specified, $\mathcal{S} = \{1, 2, 3, 4\}$, and the score of Eq.~\eqref{eq:selection} is the mean of the four absolute log ratios. Fig.~\ref{fig:selection} illustrates the full mode for one target. The eight candidates differ in the arrangement of the stiff phase and hence in their properties, and the candidate with the smallest score is selected.

The evaluation uses 100 targets, each given by the property vector of a VoronoiMedium sample from the held-out set of Section~\ref{subsec:dataset}, so that every target corresponds to a realizable microstructure of the target family. Both selection modes are applied to the same targets. For each target, the evaluated structure is the candidate with seed~0 for a single generation ($N = 1$) and the selected candidate $n^{*}$ for best-of-$N$ selection ($N = 8$).

For each property, the accuracy is measured by the relative error $|p_j - p_j^{\mathrm{tgt}}| / |p_j^{\mathrm{tgt}}|$, where $p_j$ is the property of the evaluated structure. We report its median over the targets and the fractions of targets with relative errors within $10\%$, $5\%$, and $2\%$. In the full mode, joint accuracy is measured by the fraction of targets for which $E_x$, $E_y$, and $G_{xy}$ are all within $10\%$, the corresponding fraction for all four properties, and the median over the targets of the mean relative error of the four properties. In the $E_x$-only mode, the other three properties are not targets, and only the errors of $E_x$ are reported.

The appearance of the evaluated structures is assessed with an image classifier. A ResNet-18~\cite{he2016deep} initialized with ImageNet-pretrained weights is used, and its final layer is replaced by a fully connected layer that maps the 512 features to the ten MICRO2D classes. All 87{,}379 MICRO2D images are shuffled at random and split 9:1 into 78{,}641 training and 8{,}738 test images. Each binary image is downsampled to $64 \times 64$ pixels by bilinear interpolation, replicated to three channels, and normalized to $[-1, 1]$, and random horizontal and vertical flips are used for augmentation. The network is trained with the cross-entropy loss and the Adam optimizer~\cite{adam} with a learning rate of $10^{-4}$ and cosine annealing for 20 epochs, and reaches a test accuracy of $99.42\%$. The appearance score of a set of structures is the fraction that the classifier assigns to the target family. The classifier is used only for this evaluation and plays no role in the selection.
\section{Results and analysis}
\label{sec:results}

This section evaluates the proposed approach. Unless stated otherwise, all results are obtained with the default configuration of Section~\ref{sec:implementation}: stage~1 is trained on 1{,}000 images of each of the nine source families for $10{,}000$ steps, stage~2 on $k = 20$ images of VoronoiMedium, and $N = 8$ candidates are generated for each target. Changes to this configuration are stated explicitly in the corresponding subsections. 

We first report the results obtained with the default configuration (Section~\ref{subsec:results_main}). We then examine the contribution of the two training stages (Section~\ref{subsec:results_ablation}), the sensitivity of the results to the amount of training data (Section~\ref{subsec:results_data}), and the performance on other microstructure families (Section~\ref{subsec:results_families}). The approach is then compared with a conditional DDPM trained from scratch (Section~\ref{subsec:results_ddpm}), and Section~\ref{subsec:results_limitations} discusses the limitations of this approach.

\subsection{Main results}
\label{subsec:results_main}

Table~\ref{tab:main} summarizes the results of the default configuration in both selection modes, for a single generation ($N = 1$) and best-of-$N$ selection ($N = 8$).

\begin{table}[htbp]
  \centering
  \caption{Results of the default configuration for the 100 VoronoiMedium
  targets. The evaluated structure is the seed-0 candidate for $N = 1$ and the
  selected candidate $n^{*}$ for $N = 8$. Median errors are medians over the
  targets of the relative error defined in Section~\ref{subsec:impl_generation}.
  All other entries, except the median of the mean error, are percentages of
  the 100 targets. In the $E_x$-only mode, only $E_x$ is specified; $E_y$,
  $\nu_{xy}$, and $G_{xy}$ are set to typical values obtained by linear
  regression (Section~\ref{subsec:impl_generation}), and the corresponding
  entries are omitted (---).}
  \label{tab:main}
  \small
  \begin{tabular}{lcccc}
    \hline
     & \multicolumn{2}{c}{$E_x$-only mode} & \multicolumn{2}{c}{Full mode} \\
    Metric & $N = 1$ & $N = 8$ & $N = 1$ & $N = 8$ \\
    \hline
    \multicolumn{5}{l}{\textit{Accuracy of $E_x$}} \\
    \quad Median relative error (\%)   & 8.0 & 1.2 & 7.4 & 4.8 \\
    \quad Within 10\% (\% of targets)  & 59  & 96  & 56  & 69  \\
    \quad Within 5\% (\% of targets)   & 33  & 86  & 40  & 54  \\
    \quad Within 2\% (\% of targets)   & 13  & 62  & 16  & 31  \\
    \multicolumn{5}{l}{\textit{Accuracy of the other properties: median relative error (\%)}} \\
    \quad $E_y$                        & --- & --- & 7.9 & 4.0 \\
    \quad $\nu_{xy}$                   & --- & --- & 8.0 & 3.1 \\
    \quad $G_{xy}$                     & --- & --- & 8.1 & 4.0 \\
    \multicolumn{5}{l}{\textit{Joint accuracy}} \\
    \quad $E_x$, $E_y$, $G_{xy}$ all within 10\% (\% of targets) & --- & --- & 32 & 50 \\
    \quad All four properties within 10\% (\% of targets)       & --- & --- & 31 & 47 \\
    \quad Median of the mean error of the four properties (\%)   & --- & --- & 13.5 & 5.6 \\
    \multicolumn{5}{l}{\textit{Appearance}} \\
    \quad Appearance score (\% of targets) & 92 & 89 & 93 & 93 \\
    \hline
  \end{tabular}
\end{table}

In the $E_x$-only mode, the median error of $E_x$ is $8.0\%$ for a single generation, and $59\%$ of the targets are within $10\%$. With best-of-8 selection, the median error decreases to $1.2\%$, and $96\%$, $86\%$, and $62\%$ of the targets are within $10\%$, $5\%$, and $2\%$, respectively. In the full mode, the median errors of the four properties lie between $7.4\%$ and $8.1\%$ for a single generation and between $3.1\%$ and $4.8\%$ with selection, with the largest decrease for $\nu_{xy}$. The fraction of targets with all four properties within $10\%$ increases from $31\%$ to $47\%$, and the median of the mean error of the four properties decreases from $13.5\%$ to $5.6\%$. With $N = 8$, the median error of $E_x$ is larger in the full mode ($4.8\%$) than in the $E_x$-only mode ($1.2\%$). In the full mode, the candidates are scored by the mean over the four properties, so that the selected candidate is not necessarily the one with the smallest error in $E_x$. The appearance scores lie between $89\%$ and $93\%$ in all four cases, and all structures that are not assigned to VoronoiMedium are assigned to VoronoiMediumSpaced, whose appearance is similar to that of VoronoiMedium (Fig.~\ref{fig:micro2d}).

\begin{figure}[htbp]
  \centering
  \includegraphics[width=\textwidth]{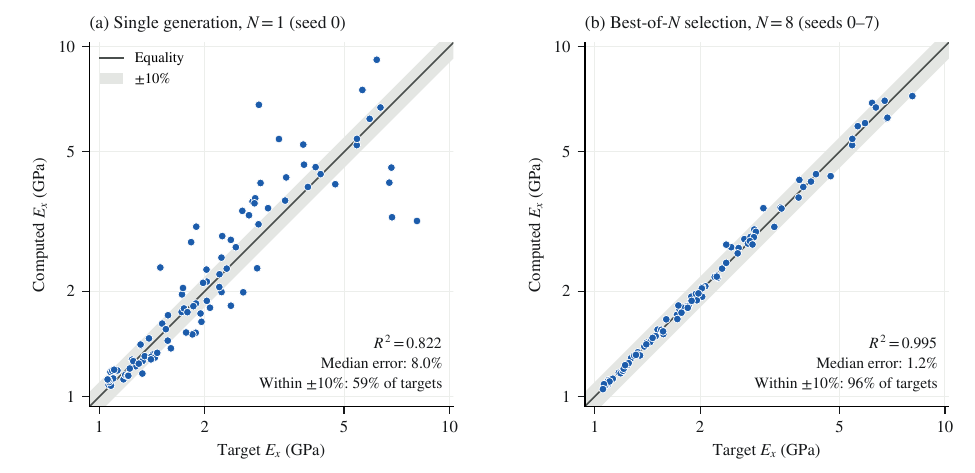}
  \caption{Computed versus target $E_x$ in the $E_x$-only mode for the 100
  VoronoiMedium targets: (a) single generation ($N = 1$, seed~0); (b)
  best-of-$N$ selection ($N = 8$, seeds 0--7). Both axes are logarithmic. The
  solid line indicates equality, and the shaded band indicates relative errors
  within $\pm10\%$.}
  \label{fig:main_scatter}
\end{figure}

Figure~\ref{fig:main_scatter} compares the computed $E_x$ with the target value $E_x^{\mathrm{tgt}}$ for the 100 targets of the $E_x$-only mode, which range from $1.06$ to $8.07$~GPa. Here and in the following, $R^2$ is computed for the logarithms of the moduli and for $\nu_{xy}$ without transformation, with respect to the line of equality. For a single generation (Fig.~\ref{fig:main_scatter}a), the computed values increase with the target over the whole range ($R^2 = 0.822$), but 41 of the 100 structures lie outside the $\pm10\%$ band, and the largest error is $138.5\%$. With best-of-8 selection (Fig.~\ref{fig:main_scatter}b), the selected structure lies within the band for 37 of these 41 targets, $R^2$ increases to $0.995$, and the largest error is $14.4\%$.

\begin{figure}[htbp]
  \centering
  \includegraphics[width=\textwidth]{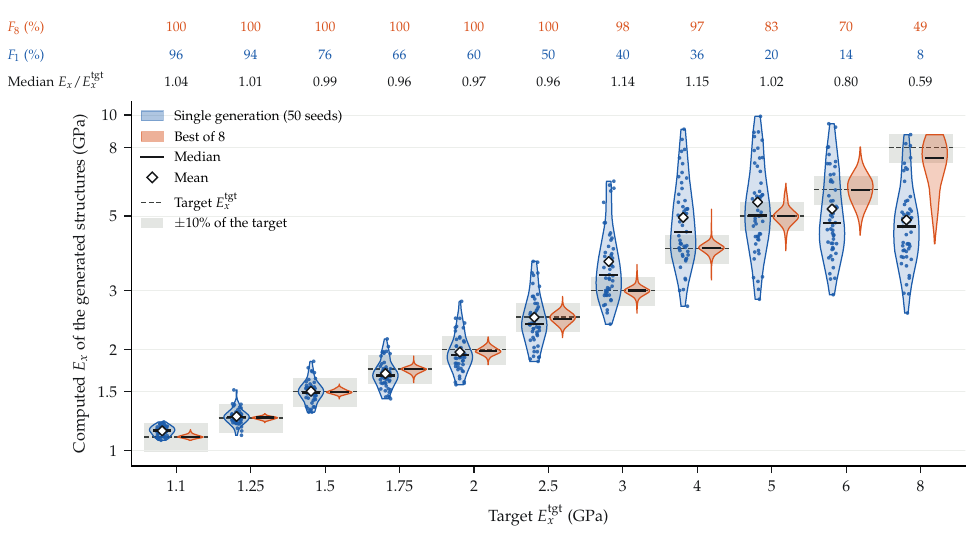}
  \caption{Computed $E_x$ of structures generated in the $E_x$-only mode for 11
  fixed targets $E_x^{\mathrm{tgt}}$. Blue: 50 single generations per target, shown as points and as a violin. Orange: distribution of the structure selected from eight candidates drawn from these 50 generations. Black lines: medians; diamonds: means of the single generations. Dashed line and gray box: target and $\pm10\%$. Top rows: median of
  $E_x/E_x^{\mathrm{tgt}}$ of the single generations; $F_1$, the fraction of
  single generations with $E_x$ within $10\%$ of the target; and $F_8$ of
  Eq.~\eqref{eq:best_of_n}. The vertical axis is logarithmic.}
  \label{fig:main_violin}
\end{figure}

The scatter of single generations, and hence the benefit of the selection, depends on the target. To characterize it independently of the 100 targets, 50 structures (seeds 0 to 49) were generated in the $E_x$-only mode for each of 11 fixed values of $E_x^{\mathrm{tgt}}$ between $1.1$ and $8$~GPa, with the other three properties set to the typical values of the family as for the 100 targets (Fig.~\ref{fig:main_violin}). These values cover the range of the 100 targets and are denser between 1 and 2~GPa, where 57 of the targets lie. Let $F_1$ denote the probability that a single generated structure has $E_x$ within $10\%$ of the target; it is estimated as the fraction of the 50 structures within this tolerance. For $E_x^{\mathrm{tgt}}$ up to $2.5$~GPa, the single generations are nearly unbiased, with medians of $E_x/E_x^{\mathrm{tgt}}$ between $0.96$ and $1.04$. Their scatter, however, increases with the target, and $F_1$ decreases from $96\%$ at $1.1$~GPa to $50\%$ at $2.5$~GPa. From 3~GPa upward, the scatter is larger still, and the generated values are in addition biased. At 3 and 4~GPa, the medians are $1.14$ and $1.15$ times the target, the distributions are skewed toward large values, with means above the medians, and $F_1$ is $40\%$ and $36\%$. At 6 and 8~GPa, the generated values are biased downward, with medians of $0.80$ and $0.59$ times the target. The targets from 3~GPa upward exceed the $E_x$ of at least 16 of the 20 training images of the family.

The selection compensates the scatter as long as a sufficient fraction of the candidates falls within the tolerance. Because the candidates of a target are generated from independent initial latents, the probability that at least one of $N$ candidates has $E_x$ within $10\%$ of the target is
\begin{equation}
  F_N = 1 - \left(1 - F_1\right)^N .
  \label{eq:best_of_n}
\end{equation}
$F_8$ is at least $97\%$ for $E_x^{\mathrm{tgt}} \le 4$~GPa, a range that contains 87 of the 100 targets, but $83\%$, $70\%$, and $49\%$ at 5, 6, and 8~GPa (Fig.~\ref{fig:main_violin}). The number of candidates required for $F_N \ge 95\%$ is at most 7 for $E_x^{\mathrm{tgt}} \le 4$~GPa and increases to 14, 20, and 36 at 5, 6, and 8~GPa. The best-of-8 distributions in Fig.~\ref{fig:main_violin} show the same behavior: up to 5~GPa, the selected structures concentrate within the $\pm10\%$ band, whereas at 6 and 8~GPa their distributions extend well beyond it.

\begin{figure}[htbp]
  \centering
  \includegraphics[width=\textwidth]{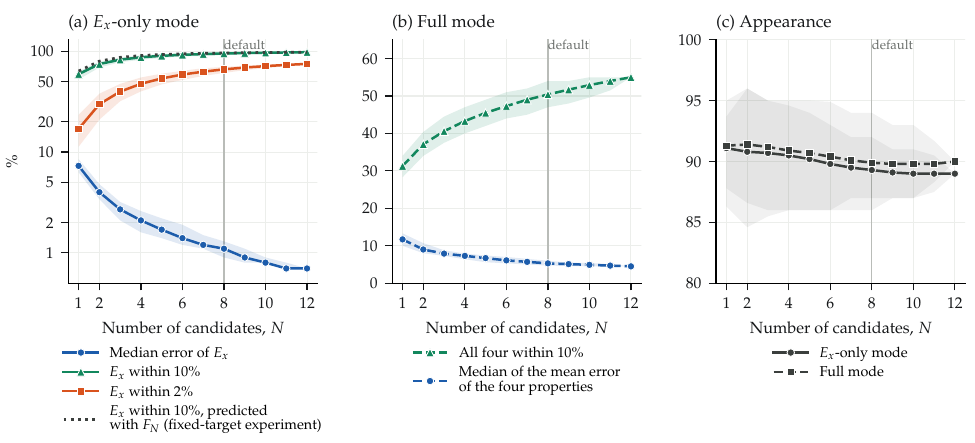}
  \caption{Effect of the number of candidates $N$ for the 100 VoronoiMedium
  targets. For each $N$, the selection is applied to all $\binom{12}{N}$ subsets
  of $N$ of the 12 candidates of each target. Lines show the mean of each metric
  over these subsets, and shaded bands show the range between the 2.5th and
  97.5th percentiles, i.e., the variation caused by the choice of the
  candidates; the bands narrow toward $N = 12$ because the subsets increasingly
  overlap. The predicted fraction in (a) is obtained with
  Eq.~\eqref{eq:best_of_n} from the fixed-target experiment of
  Fig.~\ref{fig:main_violin}.}
  \label{fig:main_N}
\end{figure}

To examine the effect of the number of candidates on the 100 targets, four further candidates were generated for each target in both selection modes, so that 12 candidates are available per target. For a given $N$, there are $\binom{12}{N}$ ways of choosing $N$ of these 12 candidates. For each of these subsets, the selection of Eq.~\eqref{eq:selection} is applied to the $N$ candidates of every target, and the metrics are computed over the 100 targets. Fig.~\ref{fig:main_N} shows the mean of these metrics over all subsets. The values of Table~\ref{tab:main}, obtained with the first candidate and with the first eight candidates, correspond to two of these subsets. For example, the median error of $E_x$ in the $E_x$-only mode is $8.0\%$ for the first candidate and $7.3\%$ on average over the 12 single candidates, and $1.2\%$ for the first eight candidates compared with an average of $1.1\%$ over all subsets of eight. In the $E_x$-only mode, the accuracy improves rapidly for small $N$ and levels off at larger $N$. The median error of $E_x$ decreases from $7.3\%$ for $N = 1$ to $2.1\%$, $1.1\%$, and $0.7\%$ for $N = 4$, $8$, and $12$, and the fraction of targets within $10\%$ increases from $59\%$ to $87\%$, $95\%$, and $98\%$. Applied to the 100 targets, with $F_1$ interpolated linearly in $\ln E_x^{\mathrm{tgt}}$ between the fixed targets and held constant outside them, Eq.~\eqref{eq:best_of_n} approximately reproduces these fractions (Fig.~\ref{fig:main_N}a), with predicted values of $64\%$, $91\%$, and $96\%$ for $N = 1$, 4, and 8. In the full mode, in which the four properties must be met by the same candidate, the improvement continues over the whole range. The fraction of targets with all four properties within $10\%$ increases from $31\%$ to $43\%$, $50\%$, and $55\%$, and the median of the mean error of the four properties decreases from $11.7\%$ to $7.3\%$, $5.3\%$, and $4.5\%$. The appearance score depends little on $N$ and lies between $89\%$ and $91\%$ in both modes. Each candidate requires one generation and one evaluation of the solver, so that the cost of the approach increases linearly with $N$. With $N = 8$, most of the attainable improvement in the $E_x$-only mode is reached, whereas the full mode would still benefit from more candidates.

In summary, a single generation follows the target with an error that is small for low target moduli and increases with the target, and best-of-$N$ selection compensates this scatter. With $N = 8$, $E_x$ is within $10\%$ for $96\%$ of the targets in the $E_x$-only mode, and all four properties are within $10\%$ for $47\%$ of the targets in the full mode. The remaining failures occur where the single generations scatter widely or are biased, in particular for targets above most of the training images of the family. In this range, the required number of candidates increases rapidly, and the selection alone cannot remove the bias.

\subsection{Two-stage analysis}
\label{subsec:results_ablation}

\begin{figure}[htbp]
  \centering
  \includegraphics[width=\textwidth]{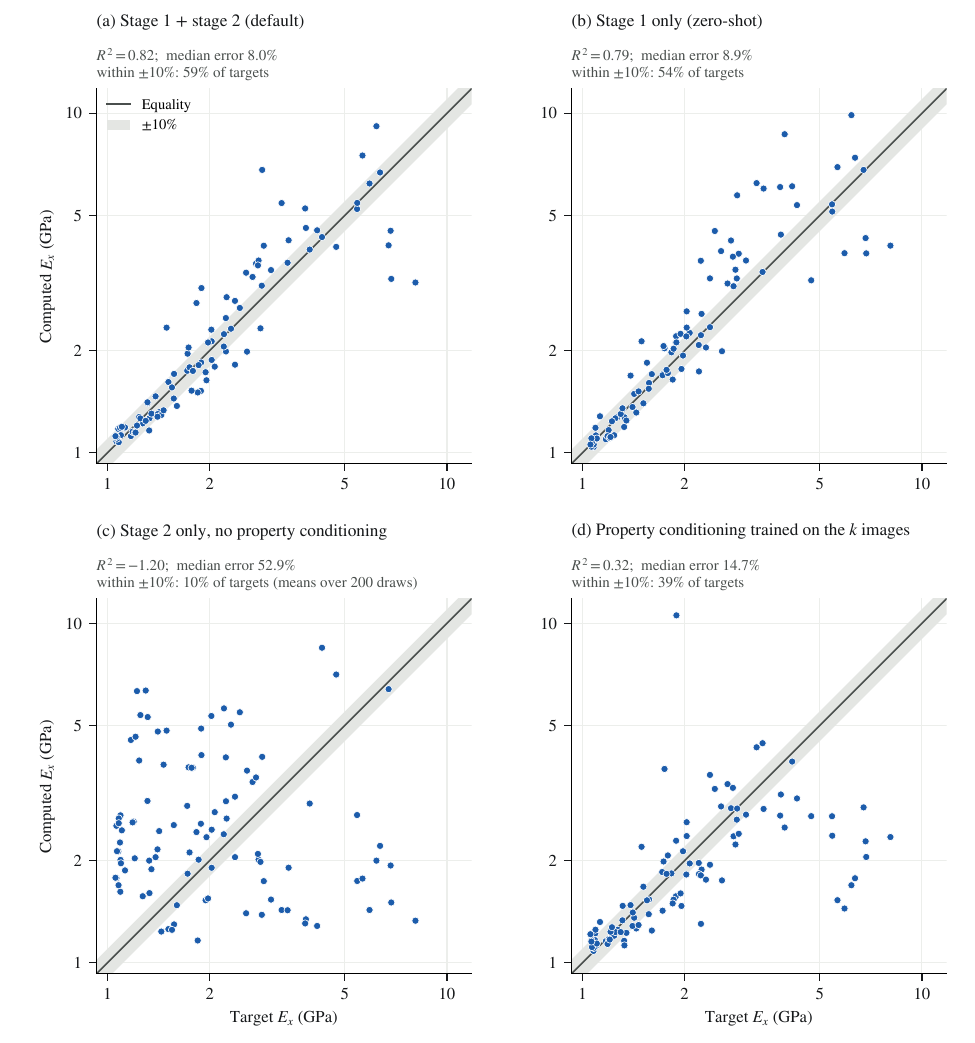}
  \caption{Computed versus target $E_x$ in the $E_x$-only mode for a single
  generation, for the 100 VoronoiMedium targets and the four configurations of
  Table~\ref{tab:ablation}. In (c), the points show one draw from the pool, in
  which the $i$-th structure of the pool is assigned to the $i$-th target; the
  values above the panel are means over 200 random draws.}
  \label{fig:ablation_scatter}
\end{figure}

The proposed approach assigns property control to stage~1, which is trained on labeled data from other families, and the appearance of the target family to stage~2, which is trained on the $k$ images. We first evaluate stage~1 on its own on the source families. We then compare the default configuration with three variants for the target family, each of which omits part of the approach: stage~1 without the family LoRA adapter (zero-shot), stage~2 without property conditioning, and property conditioning trained on the $k$ images only. The results for the target family are summarized in Table~\ref{tab:ablation} and Fig.~\ref{fig:ablation_scatter}.

\begin{table}[htbp]
  \centering
  \caption{Two-stage analysis on the 100 VoronoiMedium targets. Default:
  stage~1 and stage~2. Zero-shot: stage~1 only. No property cond.: stage~2
  only, without property conditioning. Direct: property encoder, null token,
  and property LoRA adapter trained on the $k = 20$ images only. Mean-4 med.:
  median of the mean error of the four properties.}
  \label{tab:ablation}
  \small
  \setlength{\tabcolsep}{5pt}
  \begin{tabular}{lcccccccc}
    \hline
    & & \multicolumn{2}{c}{$E_x$-only mode} & \multicolumn{3}{c}{Full mode}
      & \multicolumn{2}{c}{Appearance (\%)} \\
    \cline{3-4} \cline{5-7} \cline{8-9}
    & & Med.\ $E_x$ & $E_x$ $\le 10\%$ & Med.\ $E_x$ & All four & Mean-4
      & & \\
    Configuration & $N$ & (\%) & (\%) & (\%) & $\le 10\%$ (\%) & med.\ (\%)
      & $E_x$-only & Full \\
    \hline
    Default            & 1 & 8.0  & 59 & 7.4  & 31 & 13.5 & 92 & 93 \\
                       & 8 & 1.2  & 96 & 4.8  & 47 & 5.6  & 89 & 93 \\
    Zero-shot          & 1 & 8.9  & 54 & 13.5 & 31 & 14.9 & 1  & 3  \\
                       & 8 & 1.3  & 95 & 5.5  & 42 & 6.8  & 6  & 4  \\
    No property cond.  & 1 & 52.9 & 10 & 52.5 & 2  & 48.2 & 81 & 81 \\
                       & 8 & 8.9  & 54 & 14.4 & 14 & 15.8 & 75 & 76 \\
    Direct ($k$ images) & 1 & 14.7 & 39 & 11.9 & 23 & 15.3 & 90 & 87 \\
                       & 8 & 1.7  & 84 & 6.1  & 37 & 7.8  & 88 & 87 \\
    \hline
  \end{tabular}
\end{table}

We first evaluate stage~1 on its own, on 198 held-out samples of the nine source families (22 per family). The four properties of each sample serve as the target, the prompt contains its family name, and a single structure is generated without selection. Because the magnitude of an error also depends on the spread of the targets, the errors are compared with a shuffled-target control based on a permutation test~\cite{fisher1935design,good2005permutation}. The targets are permuted at random, so that each generated structure is compared with a target that was not used to generate it. Because the prompt contains the family name, the permutation is restricted to each family, and the values are means over 500 random permutations. For $E_x$, $E_y$, and $G_{xy}$, the median relative errors are $9.0\%$, $10.3\%$, and $7.1\%$, against $34.0\%$, $33.4\%$, and $28.6\%$ for the control (Table~\ref{tab:stage1}). The generated structures therefore follow the targets, although a single generation is only moderately accurate. The volume fraction also follows the targets, and $92\%$ of the structures are classified as the intended class. The control of $\nu_{xy}$ is weak: its median error of $6.5\%$ is only moderately below the $9.6\%$ of the control, and both values are small because of the narrow range of $\nu_{xy}$. Including $\nu_{xy}$ in the selection partly compensates this weakness, reducing its median error from $8.0\%$ to $3.1\%$ in the full mode (Table~\ref{tab:main}).

\begin{table}[htbp]
  \centering
  \caption{Stage-1 results on held-out samples of the nine source families,
  with a single generated structure per target. Values in parentheses: 95\%
  intervals over the permutations of the shuffled-target control. The volume
  fraction is that of the stiff phase, and its $R^2$ is computed without
  transformation.}
  \label{tab:stage1}
  \small
  \begin{tabular}{lcccc}
    \hline
    & $E_x$ & $E_y$ & $G_{xy}$ & $\nu_{xy}$ \\
    \hline
    Median relative error            & $9.0\%$  & $10.3\%$ & $7.1\%$  & $6.5\%$ \\
    Median relative error,           & $34.0\%$ & $33.4\%$ & $28.6\%$ & $9.6\%$ \\
    \quad shuffled targets           & (28.3--40.2\%) & (28.2--39.0\%) & (23.8--33.7\%) & (8.3--10.9\%) \\
    $R^2$                            & $0.49$   & $0.51$   & $0.60$   & $-0.20$ \\
    \hline
    $R^2$ of the volume fraction & \multicolumn{4}{c}{$0.83$} \\
    Appearance score             & \multicolumn{4}{c}{$92\%$} \\
    \hline
  \end{tabular}
\end{table}

\begin{figure}[htbp]
  \centering
  \includegraphics[width=\textwidth]{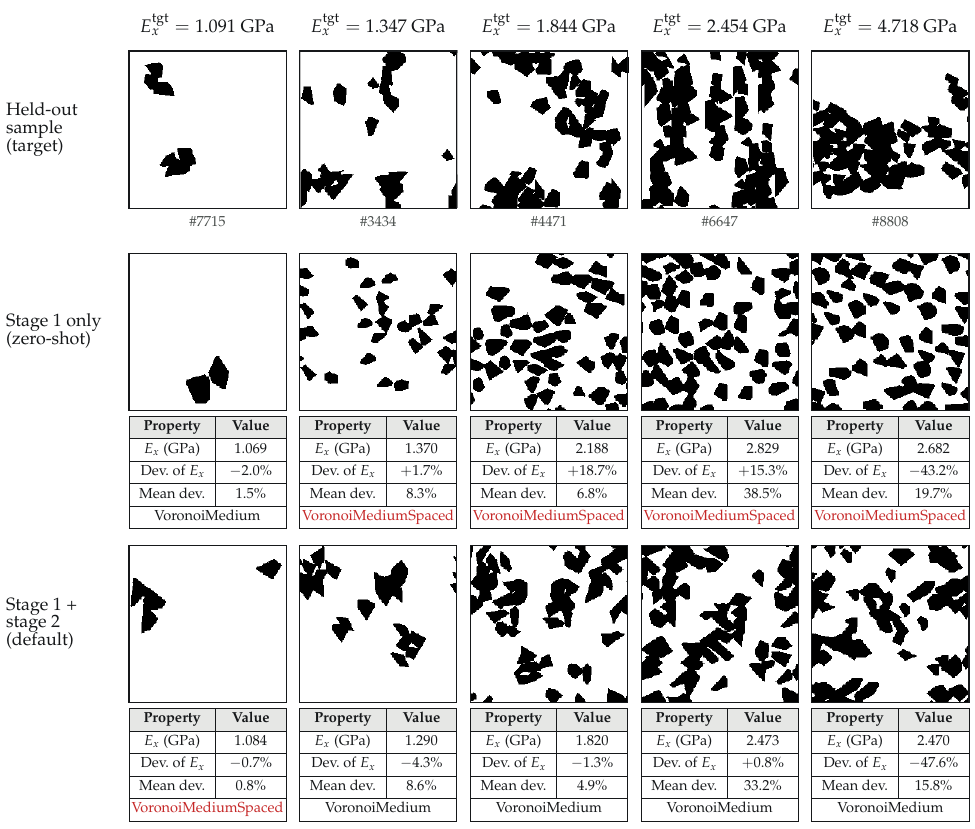}
    \caption{Examples for five of the 100 targets, ordered by $E_x^{\mathrm{tgt}}$. The held-out samples whose properties define the targets are shown with their dataset indices. Each generated structure is the best of eight candidates; the table below it gives the computed $E_x$, its deviation from $E_x^{\mathrm{tgt}}$, the mean relative deviation of the four properties, and the family assigned by the classifier, shown in red if it is not VoronoiMedium.}
  \label{fig:zeroshot_examples}
\end{figure}

In the zero-shot variant, the stage-1 model is applied to VoronoiMedium, which is not among the source families, without a family LoRA adapter. The prompt contains the family name in the format of stage~1, ``a black and white VoronoiMedium microstructure'', and no VoronoiMedium image is used for training. Apart from the prompt and the absence of the family LoRA adapter, all settings are those of the default configuration. The property accuracy of this variant is close to that of the default configuration (Fig.~\ref{fig:ablation_scatter}a,b and Table~\ref{tab:ablation}). In the $E_x$-only mode, the median error of $E_x$ is $8.9\%$ for a single generation and $1.3\%$ with best-of-8 selection, compared with $8.0\%$ and $1.2\%$, and $95\%$ of the targets are within $10\%$ after selection, compared with $96\%$. In the full mode, the difference is larger for a single generation, with median $E_x$ errors of $13.5\%$ and $7.4\%$; after selection, all four properties are within $10\%$ for $42\%$ of the targets, compared with $47\%$. The appearance, in contrast, is not transferred. Only $4\%$ to $6\%$ of the selected structures are classified as VoronoiMedium, compared with $89\%$ to $93\%$ for the default configuration. Of all 1{,}600 zero-shot candidates, i.e., eight for each of the 100 targets in both selection modes, $89\%$ are assigned to VoronoiMediumSpaced, a source family whose name resembles that of the target family. Fig.~\ref{fig:zeroshot_examples} shows examples for five targets. The zero-shot structures consist of separated polygonal particles with gaps between them, as in VoronoiMediumSpaced, whereas the structures of the default configuration, like the held-out samples, contain clustered polygonal grains that touch each other. The property control is therefore learned in stage~1 and transfers to a family that is not among the source families, whereas the appearance of that family is provided by stage~2.

In the second variant (stage~2 only), stage~1 is omitted and no property conditioning is used. A family LoRA adapter is trained on the original Stable Diffusion~1.5 weights with the same $k$ images and the same settings as in stage~2, but without property tokens, which corresponds to DreamBooth with a LoRA adapter. Because this model does not receive the target, its candidates do not depend on the target. We therefore generate a pool of 1{,}920 structures with the prompt ``a black and white [V] microstructure'' and the sampling settings of Section~\ref{subsec:impl_generation}. For each target, $N$ candidates are drawn at random from the pool, and the selection of Eq.~\eqref{eq:selection} is applied to them; the reported values are means over 200 random draws. For a single generation, the median error of $E_x$ is $52.9\%$ and $R^2 = -1.20$ (Fig.~\ref{fig:ablation_scatter}c). With best-of-8 selection, the median error decreases to $8.9\%$, and $54\%$ of the targets are within $10\%$, compared with $1.2\%$ and $96\%$ for the default configuration. In the full mode, all four properties are within $10\%$ for $14\%$ of the targets after selection, compared with $47\%$. The selection can only choose among the candidates, and the candidates of this variant are distributed independently of the target. The median $E_x$ of the pool is $2.39$~GPa, whereas that of the targets is $1.85$~GPa, and $23\%$ of the targets lie below the 5th percentile of the pool. The appearance score of this variant is $81\%$ for a single generation and $75\%$ to $76\%$ after selection, lower than that of the default configuration.

In the third variant, stage~1 is replaced by training the property encoder, the null token, and the property LoRA adapter on the $k$ images only, starting from the original Stable Diffusion~1.5 weights. The prompt is ``a black and white [V] microstructure'', and all other training settings are those of stage~1, including $10{,}000$ steps with a batch size of 8. No family LoRA adapter is trained. This variant uses the same images and labels of the target family as the proposed approach, but no data from other families. It learns a property control: for a single generation in the $E_x$-only mode, the median error of $E_x$ is $14.7\%$, against $40.9\%$ for the shuffled-target control, and $R^2 = 0.32$ (Fig.~\ref{fig:ablation_scatter}d). This control is less accurate than that of the two-stage approach, for which the median error is $8.0\%$ and $R^2 = 0.82$. With best-of-8 selection, the median error decreases to $1.7\%$, and $84\%$ of the targets are within $10\%$, compared with $1.2\%$ and $96\%$. The difference increases with the target modulus. Dividing the targets into thirds by $E_x^{\mathrm{tgt}}$, the fractions within $10\%$ after selection are $100\%$, $85\%$, and $67\%$ for the lower, middle, and upper thirds ($E_x^{\mathrm{tgt}} > 2.31$~GPa), compared with $100\%$, $100\%$, and $88\%$ for the default configuration. In the full mode, all four properties are within $10\%$ for $37\%$ of the targets after selection, compared with $47\%$, and the median of the mean error of the four properties is $7.8\%$, compared with $5.6\%$. The appearance score after selection is $87\%$ to $88\%$, slightly lower than the $89\%$ to $93\%$ of the default configuration. The training required for each new family is also larger: this variant trains $5.07$~million parameters for $10{,}000$ steps with a batch size of 8, whereas stage~2 trains $3.19$~million parameters for $3{,}000$ steps with a batch size of 4.

In summary, the three variants separate the contributions of the two stages. The property control of the proposed approach is learned in stage~1 from labeled data of other families and transfers to the target family with nearly the same accuracy in the $E_x$-only mode. Stage~2 provides the appearance of the target family, which stage~1 alone does not reproduce, and improves the single-generation accuracy in the full mode. When only the $k$ images of the target family are used, they provide either no property control, if no property conditioning is used, or a less accurate one, if the property conditioning is trained on them. Best-of-$N$ selection reduces these differences but does not remove them. When only a few images of the target family are available, it is therefore advantageous to separate the two tasks: the property control is learned once from a large labeled dataset of other families, and the appearance is learned from the few images of the target family. This separation also reduces the training required for each new family to that of the family LoRA adapter.
 
\subsection{Sensitivity to the amount of training data}
\label{subsec:results_data}

\begin{figure}[htbp]
  \centering
  \includegraphics[width=\textwidth]{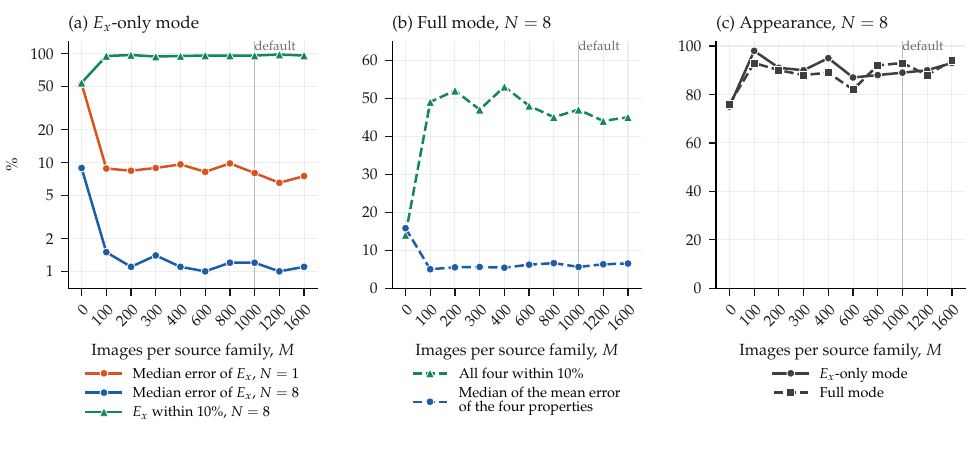}
  \caption{Sensitivity to the number of images per source family used in
  stage~1, $M$, for the 100 VoronoiMedium targets ($k = 20$). The values of $M$
  are equally spaced on the horizontal axis, and the point $M = 0$ is the
  stage-2-only variant of Table~\ref{tab:ablation}. The values are listed in
  Table~\ref{tab:data_n}.}
  \label{fig:data_n}
\end{figure}

\begin{figure}[htbp]
  \centering
  \includegraphics[width=\textwidth]{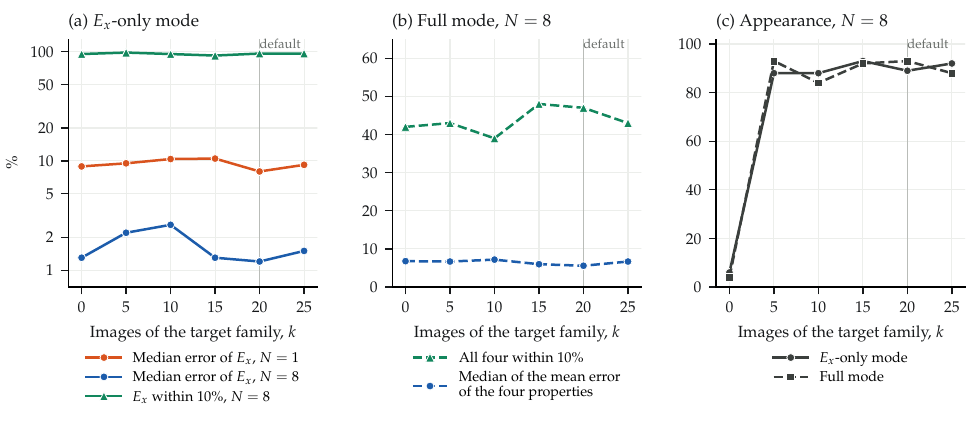}
  \caption{Sensitivity to the number of images of the target family used in
  stage~2, $k$, for the 100 VoronoiMedium targets ($M = 1{,}000$). The point
  $k = 0$ is the zero-shot variant of Table~\ref{tab:ablation}. The values,
  together with those for the further image sets with $k = 15$, are listed in
  Table~\ref{tab:data_k}.}
  \label{fig:data_k}
\end{figure}

The approach uses two kinds of training data: the $M$ labeled images of each source family in stage~1 and the $k$ images of the target family in stage~2. We vary each of them while the other is kept at its default value ($M = 1{,}000$, $k = 20$). The results are listed in Tables~\ref{tab:data_n} and~\ref{tab:data_k} and shown in Figs.~\ref{fig:data_n} and~\ref{fig:data_k}.

\begin{table}[htbp]
  \centering
  \caption{Sensitivity to the number of images per source family used in
  stage~1, $M$, with $k = 20$. The row $M = 0$ is the stage-2-only variant of
  Table~\ref{tab:ablation}. The last two rows are the models for $M = 1200$
  and 1600 trained for $12{,}000$ and $16{,}000$ steps instead of $10{,}000$.
  Abbreviations as in Table~\ref{tab:ablation}.}
  \label{tab:data_n}
  \small
  \setlength{\tabcolsep}{4pt}
  \begin{tabular}{lccccccc}
    \hline
    & \multicolumn{3}{c}{$E_x$-only mode} & \multicolumn{2}{c}{Full mode, $N = 8$}
      & \multicolumn{2}{c}{Appearance, $N = 8$} \\
    \cline{2-4} \cline{5-6} \cline{7-8}
    & Med.\ $E_x$ & Med.\ $E_x$ & $E_x$ $\le 10\%$ & All four & Mean-4 & & \\
    $M$ & $N = 1$ (\%) & $N = 8$ (\%) & $N = 8$ (\%) & $\le 10\%$ (\%) & med.\ (\%)
      & $E_x$-only (\%) & Full (\%) \\
    \hline
    0 (no stage~1) & 52.9 & 8.9 & 54 & 14 & 15.8 & 75 & 76 \\
    100 & 8.8 & 1.5 & 95 & 49 & 5.0 & 98 & 93 \\
    200 & 8.4 & 1.1 & 97 & 52 & 5.5 & 91 & 90 \\
    300 & 8.9 & 1.4 & 94 & 47 & 5.6 & 90 & 88 \\
    400 & 9.6 & 1.1 & 95 & 53 & 5.4 & 95 & 89 \\
    600 & 8.2 & 1.0 & 96 & 48 & 6.2 & 87 & 82 \\
    800 & 9.8 & 1.2 & 96 & 45 & 6.6 & 88 & 92 \\
    1000 (default) & 8.0 & 1.2 & 96 & 47 & 5.6 & 89 & 93 \\
    1200 & 6.5 & 1.0 & 98 & 44 & 6.3 & 90 & 88 \\
    1600 & 7.5 & 1.1 & 96 & 45 & 6.5 & 93 & 94 \\
    \hline
    1200 ($12{,}000$ steps) & 8.9 & 1.5 & 97 & 49 & 5.7 & 89 & 94 \\
    1600 ($16{,}000$ steps) & 7.7 & 1.0 & 97 & 51 & 5.7 & 91 & 87 \\
    \hline
  \end{tabular}
\end{table}

In the first series, stage~1 is trained with $M = 100$, 200, 300, 400, 600, 800, 1{,}000, 1{,}200, and 1{,}600. For each source family, the images are taken as the first $M$ images of a fixed random permutation, so that smaller sets are contained in larger ones. All stage-1 models are evaluated after $10{,}000$ steps, and a family LoRA adapter is trained on each of them with the default settings of stage~2. The case $M = 0$ is the stage-2-only variant of Section~\ref{subsec:results_ablation}. Between $M = 0$ and $M = 100$, the results change substantially (Table~\ref{tab:data_n} and Fig.~\ref{fig:data_n}). With best-of-8 selection in the $E_x$-only mode, the median error of $E_x$ decreases from $8.9\%$ to $1.5\%$, and the fraction of targets within $10\%$ increases from $54\%$ to $95\%$; in the full mode, the fraction of targets with all four properties within $10\%$ increases from $14\%$ to $49\%$. Between $M = 100$ and $M = 1{,}600$, the results show no systematic trend. After selection, the median error of $E_x$ lies between $1.0\%$ and $1.5\%$, $94\%$ to $98\%$ of the targets are within $10\%$, and all four properties are within $10\%$ for $44\%$ to $53\%$ of the targets; for a single generation, the median error of $E_x$ lies between $6.5\%$ and $9.8\%$. The appearance score varies between $87\%$ and $98\%$ in the $E_x$-only mode and between $82\%$ and $94\%$ in the full mode, also without a trend in $M$. In this setting, about 100 labeled images per source family, i.e., 900 images in total, are therefore sufficient for stage~1. 

For $M = 1{,}200$ and $1{,}600$, the $10{,}000$-step models are intermediate checkpoints of training runs that were continued to $12{,}000$ and $16{,}000$ steps, in proportion to the amount of data, and a family LoRA adapter is also trained on each of the final models (last two rows of Table~\ref{tab:data_n}). The longer training changes the results only within the range of the series above. After selection, the median errors of $E_x$ are $1.5\%$ and $1.0\%$, compared with $1.0\%$ and $1.1\%$ after $10{,}000$ steps, and all four properties are within $10\%$ for $49\%$ and $51\%$ of the targets, compared with $44\%$ and $45\%$.

In the second series, the family LoRA adapter is trained on $k = 5$, 10, 15, 20, and 25 images of the target family, with the default stage-1 model. The image sets are nested, i.e., each set contains the smaller ones, and in the $E_x$-only mode, the typical values are obtained from the $k$ images of each set. The case $k = 0$ is the zero-shot variant of Section~\ref{subsec:results_ablation}. The property accuracy depends only weakly on $k$ (Table~\ref{tab:data_k} and Fig.~\ref{fig:data_k}). After selection, the median error of $E_x$ lies between $1.2\%$ and $2.6\%$, $92\%$ to $98\%$ of the targets are within $10\%$, and all four properties are within $10\%$ for $39\%$ to $48\%$ of the targets, without a monotonic trend in $k$; for a single generation, the median error of $E_x$ lies between $8.0\%$ and $10.5\%$. The zero-shot variant reaches a comparable property accuracy, with $1.3\%$, $95\%$, and $42\%$. The appearance score is between $88\%$ and $93\%$ in the $E_x$-only mode and between $84\%$ and $93\%$ in the full mode for $k = 5$ to 25, compared with $6\%$ and $4\%$ for $k = 0$. According to the classifier, five images of the target family are therefore sufficient to obtain an appearance score similar to that obtained with 20.

To assess the influence of the choice of images, the family LoRA adapter is also trained with $k = 15$ on three further image sets drawn at random (sets B, C, and D in Table~\ref{tab:data_k}), which are disjoint from each other, from the nested sets, and from the targets. The property accuracy varies little among the four sets of 15 images. After selection, the median error of $E_x$ lies between $1.3\%$ and $2.7\%$, $91\%$ to $93\%$ of the targets are within $10\%$, and all four properties are within $10\%$ for $40\%$ to $48\%$ of the targets. The appearance score varies more, between $80\%$ and $93\%$ in the $E_x$-only mode and between $73\%$ and $92\%$ in the full mode. For a fixed $k$, the choice of the images therefore changes the appearance score more than a change of $k$ between 5 and 25 does.

\begin{table}[htbp]
  \centering
  \caption{Sensitivity to the number of images of the target family used in
  stage~2, $k$, with $M = 1{,}000$. The rows $k = 5$ to 25 use nested image
  sets; sets B to D are three further sets of 15 images. The row $k = 0$ is
  the zero-shot variant of Table~\ref{tab:ablation}. }
  \label{tab:data_k}
  \small
  \setlength{\tabcolsep}{4pt}
  \begin{tabular}{lccccccc}
    \hline
    & \multicolumn{3}{c}{$E_x$-only mode} & \multicolumn{2}{c}{Full mode, $N = 8$}
      & \multicolumn{2}{c}{Appearance, $N = 8$} \\
    \cline{2-4} \cline{5-6} \cline{7-8}
    & Med.\ $E_x$ & Med.\ $E_x$ & $E_x$ $\le 10\%$ & All four & Mean-4 & & \\
    $k$ & $N = 1$ (\%) & $N = 8$ (\%) & $N = 8$ (\%) & $\le 10\%$ (\%) & med.\ (\%)
      & $E_x$-only (\%) & Full (\%) \\
    \hline
    0 (stage~1 only) & 8.9 & 1.3 & 95 & 42 & 6.8 & 6 & 4 \\
    5 & 9.5 & 2.2 & 98 & 43 & 6.7 & 88 & 93 \\
    10 & 10.4 & 2.6 & 95 & 39 & 7.2 & 88 & 84 \\
    15 & 10.5 & 1.3 & 92 & 48 & 6.0 & 93 & 92 \\
    20 (default) & 8.0 & 1.2 & 96 & 47 & 5.6 & 89 & 93 \\
    25 & 9.2 & 1.5 & 96 & 43 & 6.7 & 92 & 88 \\
    \hline
    15, set B & 10.5 & 2.7 & 93 & 40 & 6.9 & 90 & 81 \\
    15, set C & 8.4 & 1.6 & 92 & 48 & 5.9 & 82 & 81 \\
    15, set D & 9.0 & 1.4 & 91 & 45 & 6.5 & 80 & 73 \\
    \hline
  \end{tabular}
\end{table}

In summary, stage~1 requires only a moderate amount of labeled data from other families: about 100 images per source family give results that do not improve further with more data or longer training. For the target family, the property accuracy changes little between $k = 5$ and $k = 25$, and the appearance score depends more on which images are used than on their number. The comparison with $k = 0$ further shows how the two stages divide the task. Without any image of the target family, the property accuracy after selection already lies within the range obtained with $k = 5$ to 25 (Fig.~\ref{fig:data_k}a,b), whereas the appearance score is only $6\%$ and $4\%$ (Fig.~\ref{fig:data_k}c). With five images, the appearance score increases to $88\%$ and $93\%$ and changes little for larger $k$. This agrees with the conclusion of Section~\ref{subsec:results_ablation} that stage~1 learns the property control, and stage~2 mainly adapts the appearance to the target family.

\subsection{Generalization to other microstructure families}
\label{subsec:results_families}

\begin{figure}[htbp]
  \centering
  \includegraphics[width=\textwidth]{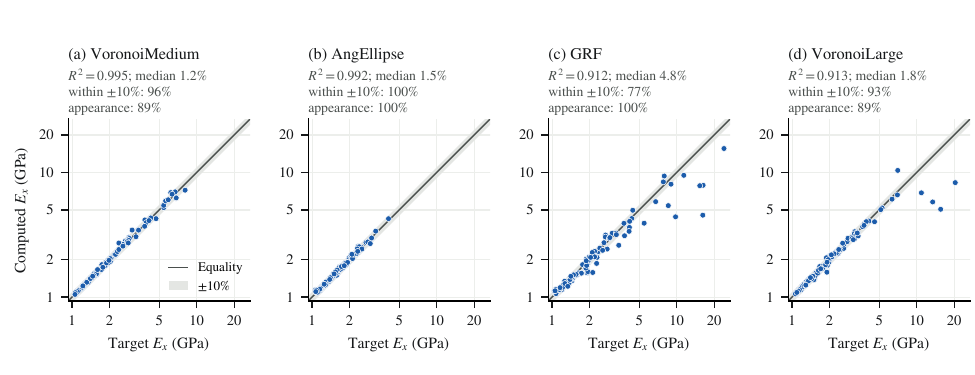}
  \caption{Computed versus target $E_x$ in the $E_x$-only mode after
  best-of-8 selection for the 100 held-out targets of each family.}
  \label{fig:families_scatter}
\end{figure}

\begin{figure}[htbp]
  \centering
  \includegraphics[width=\textwidth]{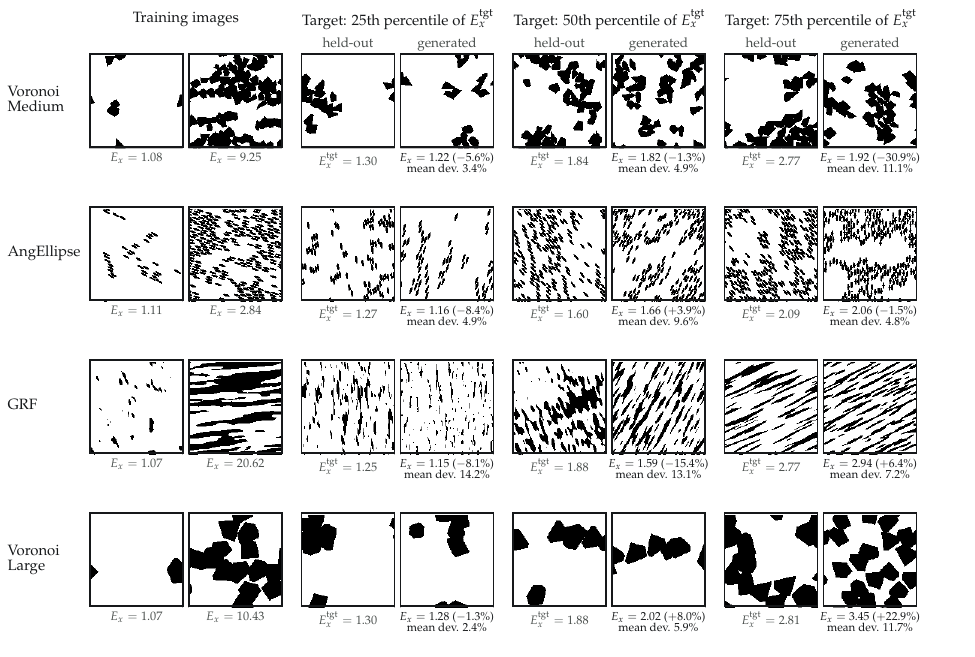}
  \caption{Examples for the four families (rows). Left: the training images
  with the lowest and highest $E_x$ among the $k = 20$ training images. Right:
  for three targets, the held-out sample whose properties define the target and
  the structure selected from eight candidates in the full mode. Mean dev.:
  mean relative deviation of the four properties. All moduli in GPa.}
  \label{fig:families_examples}
\end{figure}

All results so far were obtained for VoronoiMedium, which we also used to develop the approach. To assess whether the approach transfers to other families, we apply it to three further MICRO2D families, AngEllipse, GRF, and VoronoiLarge. These families were drawn at random from the nine source families once, before any of the corresponding runs. Because each of them is part of the default stage-1 training data, the complete procedure is repeated for each family: stage~1 is trained anew on the remaining nine families, which now include VoronoiMedium, with $M = 1{,}000$ and $10{,}000$ steps; the family LoRA adapter is trained on $k = 20$ images of the new family; and the approach is evaluated on 100 samples of that family, which do not overlap with the $k$ images. The selection modes, sampling settings, selection rule, and metrics are those of Section~\ref{subsec:impl_generation}, and in the $E_x$-only mode, the typical values are obtained from the $k$ images of each family. VoronoiMedium with the default configuration serves as the reference. The results are listed in Table~\ref{tab:families} and shown in Figs.~\ref{fig:families_scatter} and~\ref{fig:families_examples}.

\begin{table}[htbp]
  \centering
  \caption{Results for the four target families, each with $M = 1{,}000$ and
  $k = 20$ and evaluated on 100 held-out targets of the family. VoronoiMedium is
  the default configuration. Abbreviations as in Table~\ref{tab:ablation}.}
  \label{tab:families}
  \small
  \setlength{\tabcolsep}{4pt}
  \begin{tabular}{lccccccc}
    \hline
    & \multicolumn{3}{c}{$E_x$-only mode} & \multicolumn{2}{c}{Full mode, $N = 8$}
      & \multicolumn{2}{c}{Appearance, $N = 8$} \\
    \cline{2-4} \cline{5-6} \cline{7-8}
    & Med.\ $E_x$ & Med.\ $E_x$ & $E_x$ $\le 10\%$ & All four & Mean-4 & & \\
    Family & $N = 1$ (\%) & $N = 8$ (\%) & $N = 8$ (\%) & $\le 10\%$ (\%) & med.\ (\%)
      & $E_x$-only (\%) & Full (\%) \\
    \hline
    VoronoiMedium & 8.0  & 1.2 & 96  & 47 & 5.6  & 89  & 93  \\
    AngEllipse    & 8.8  & 1.5 & 100 & 69 & 3.7  & 100 & 100 \\
    GRF           & 26.8 & 4.8 & 77  & 30 & 10.3 & 100 & 100 \\
    VoronoiLarge  & 11.4 & 1.8 & 93  & 38 & 7.1  & 89  & 96  \\
    \hline
  \end{tabular}
\end{table}

For AngEllipse and VoronoiLarge, the property accuracy is similar to that for VoronoiMedium (Table~\ref{tab:families}). With best-of-8 selection in the $E_x$-only mode, the median error of $E_x$ is $1.5\%$ and $1.8\%$, compared with $1.2\%$ for VoronoiMedium, and $100\%$ and $93\%$ of the targets are within $10\%$, compared with $96\%$. In the full mode, all four properties are within $10\%$ for $69\%$ and $38\%$ of the targets after selection, compared with $47\%$. GRF is the most difficult of the four families. For a single generation, the median error of $E_x$ is $26.8\%$; after selection, it is $4.8\%$, $77\%$ of the targets are within $10\%$, and all four properties are within $10\%$ for $30\%$ of the targets in the full mode. Its deviations are concentrated at large target moduli (Fig.~\ref{fig:families_scatter}c). Dividing the GRF targets into thirds by $E_x^{\mathrm{tgt}}$, $100\%$, $88\%$, and $42\%$ of the targets are within $10\%$ after selection for the lower, middle, and upper thirds ($E_x^{\mathrm{tgt}} > 2.28$~GPa), compared with $100\%$, $100\%$, and $88\%$ for VoronoiMedium; the GRF targets reach $E_x = 24.0$~GPa, compared with $8.1$~GPa for VoronoiMedium. A further contribution is likely to come from the typical values of the $E_x$-only mode. For GRF, the least-squares fits of $\ln E_y$ and $\ln G_{xy}$ on $\ln E_x$ over the $k$ images explain only $14\%$ and $39\%$ of the variance, compared with $57\%$ and $84\%$ for VoronoiMedium (Appendix~\ref{app:typical}), so that the typical values can deviate considerably from the properties of the target samples. Consistent with this, the single-generation median error of $E_x$ for GRF decreases from $26.8\%$ in the $E_x$-only mode to $13.9\%$ in the full mode, in which the actual properties of the target samples are given, whereas the two modes differ by less than one percentage point for the other three families. For VoronoiLarge, the largest deviations occur for the four targets whose $E_x$ exceeds the largest value among its $k$ training images ($10.4$~GPa); their median error after selection is $58.1\%$, compared with $1.6\%$ for the remaining targets. The appearance score is $100\%$ for AngEllipse and GRF in both selection modes and $89\%$ and $96\%$ for VoronoiLarge, compared with $89\%$ and $93\%$ for VoronoiMedium. The VoronoiLarge structures that are not assigned to VoronoiLarge are mostly assigned to VoronoiMedium and VoronoiMediumSpaced, two of its source families. In the examples of Fig.~\ref{fig:families_examples}, the generated structures reproduce the characteristic features of each family, such as the aligned small elliptical inclusions of AngEllipse, the elongated and oriented domains of GRF, and the large polygonal grains of VoronoiLarge.

\begin{figure}[htbp]
  \centering
  \includegraphics[width=\textwidth]{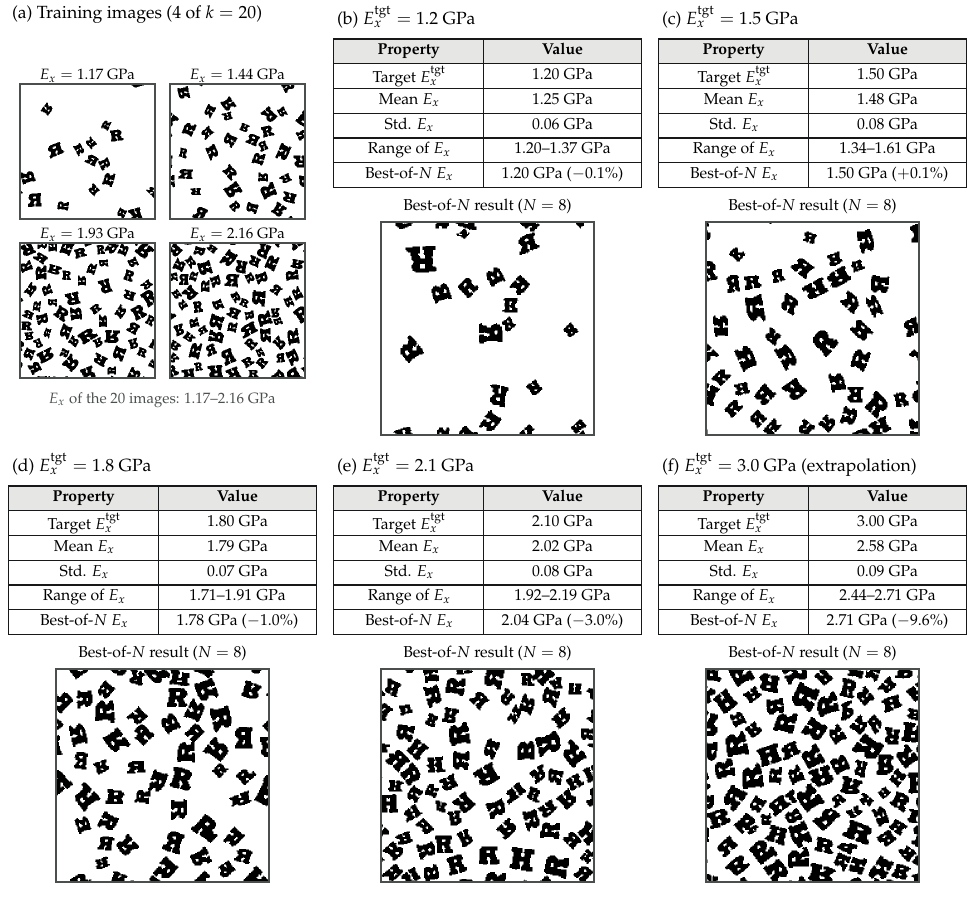}
  \caption{Synthetic family RGlyph, which is not part of MICRO2D. (a) Four of
  the $k = 20$ training images, from the lowest to the highest $E_x$. (b)--(f)
  Results in the $E_x$-only mode for the five targets, with statistics over the
  $N = 8$ candidates and the selected structure; the target in (f) lies above
  the range of $E_x$ of the training images.}
  \label{fig:ood_family}
\end{figure}

To examine whether the approach is restricted to the morphologies of MICRO2D, we also apply it to a synthetic family that is not part of the dataset. We generate 20 microstructures of an artificial family, referred to as RGlyph, in which copies of the letter R with random size, aspect ratio, orientation, and mirroring are placed without overlap in a periodic $256 \times 256$ image (Fig.~\ref{fig:ood_family}a). The phase properties are those of Section~\ref{subsec:dataset}, and the effective properties are computed with the same solver; $E_x$ of the 20 images ranges from $1.17$ to $2.16$~GPa. A family LoRA adapter is trained on these images with the default settings and combined with the stage-1 modules of the default configuration, and the typical values of the $E_x$-only mode are obtained from the 20 images. Eight candidates are generated in the $E_x$-only mode for each of five targets, $E_x^{\mathrm{tgt}} = 1.2$, $1.5$, $1.8$, $2.1$, and $3.0$~GPa, of which the last lies above the range of the training images and therefore requires extrapolation (Fig.~\ref{fig:ood_family}b--f). For the four targets within this range, the target lies within the range of $E_x$ of the eight candidates, the mean $E_x$ deviates from the target by at most $4.4\%$, the standard deviation is between $0.06$ and $0.08$~GPa, and the selected structure is within $3.0\%$ of the target. For the extrapolated target of $3.0$~GPa, all eight candidates are stiffer than any training image, with $E_x$ between $2.44$ and $2.71$~GPa, but remain below the target, so that the selected structure deviates by $-9.6\%$. The generated structures consist of R-shaped inclusions of varying size and orientation, as in the training images, although some inclusions are incomplete or touch a neighbor. Because these inclusions are isolated, $E_x$ in this family depends mainly on the stiff-phase fraction. Within this scope, the results indicate that the approach is not restricted to the morphologies of MICRO2D and extends, to a limited degree, beyond the property range of the training images.

In summary, the approach transfers without changes to its settings both to further MICRO2D families and to the synthetic family RGlyph outside the dataset. After selection, the property accuracy for AngEllipse and VoronoiLarge is similar to that for VoronoiMedium, and the appearance score is at least $89\%$ for all four MICRO2D families. The accuracy decreases mainly for targets at high moduli or beyond the range of the $k$ training images, as for GRF, VoronoiLarge, and the extrapolated target of RGlyph.

\subsection{Comparison with a conditional DDPM trained from scratch}
\label{subsec:results_ddpm}

Stage~1 of the proposed approach adapts the pretrained Stable Diffusion~1.5 UNet with a LoRA adapter. To assess the role of the pretrained model, we replace stage~1 by a conditional latent DDPM whose UNet is trained from scratch. A diffusion model trained from scratch on only the $k$ images of the new family is not considered, because diffusion models trained on small datasets tend to reproduce their training images~\cite{somepalli2023diffusion}. Instead, the DDPM is trained on the same stage-1 data as the property LoRA adapter and is then adapted to the new family with the same family LoRA procedure, so that both approaches use the same $k = 20$ VoronoiMedium images.

The UNet of the DDPM has the architecture of the Stable Diffusion~1.5 UNet with reduced channel widths (Table~\ref{tab:ddpm_setup}). Because the arrangement of the attention layers is unchanged, with 16 transformer blocks and a cross-attention dimension of 768, the frozen VAE and CLIP text encoder of Stable Diffusion~1.5, the property encoder of Section~\ref{subsec:impl_stage1}, and a family LoRA adapter on the same 128 linear layers can be used without change. The UNet and the property encoder are initialized randomly and trained jointly on $M = 1{,}000$ images of each of the nine source families, with the same augmentation, prompts, noise schedule, offset noise, and property dropout as stage~1; an exponential moving average of the weights is used for sampling. A family LoRA adapter is then trained on the DDPM with the settings of Section~\ref{subsec:impl_stage2} on the same 20 VoronoiMedium images. Because the UNet of the DDPM is narrower, this adapter has $1.51$~million parameters at the same rank, compared with $3.19$~million for the proposed approach. To examine whether this lower capacity affects the results, a second family LoRA adapter with $r = \alpha = 32$ and $3.02$~million parameters is trained; unless stated otherwise, the DDPM results refer to the adapter with $r = 16$. The sampling settings, targets, selection rule, and metrics are those of Section~\ref{subsec:impl_generation}.

\begin{table}[htbp]
  \centering
  \caption{Settings and training cost of stage~1 of the proposed approach and
  of the DDPM trained from scratch. For the DDPM, the values of the family LoRA
  adapter with $r = 32$ are given after the semicolon. Training times refer to
  the training loop on one NVIDIA H200 NVL GPU.}
  \label{tab:ddpm_setup}
  \small
  \begin{tabular}{lll}
    \hline
    Item & Proposed approach (stage~1) & DDPM \\
    \hline
    UNet & Stable Diffusion~1.5, & Stable Diffusion~1.5 architecture, \\
         & pretrained, frozen & random initialization \\
    Channel widths of the UNet & 320, 640, 1280, 1280 & 128, 256, 512, 512 \\
    Trained modules & Property encoder, & UNet, property encoder \\
                    & property LoRA adapter ($r = 16$) & \\
    Trainable parameters (million) & $5.07$ & $144$ \\
    Parameters of UNet and encoder (million) & $861$ & $144$ \\
    Batch size / steps & 8 / 10{,}000 & 32 / 100{,}000 \\
    Training samples processed & 80{,}000 & 3{,}200{,}000 \\
    Learning rate & $10^{-4}$ (LoRA), & $10^{-4}$ (UNet), \\
                  & $3\times10^{-4}$ (encoder) & $3\times10^{-4}$ (encoder) \\
    Warm-up & --- & 1{,}000 steps, linear \\
    Moving average of the weights & --- & Decay $0.9999$ \\
    Training time & 39~min & 6~h 50~min \\
    \hline
    Family LoRA: rank $r = \alpha$ & 16 & 16; 32 \\
    Family LoRA: parameters (million) & $3.19$ & $1.51$; $3.02$ \\
    Family LoRA: training time & 11~min & 11~min; 11~min \\
    \hline
  \end{tabular}
\end{table}

We first compare the two models without a family LoRA adapter on the 198 held-out samples of the nine source families of Table~\ref{tab:stage1}, with one generation per target (Table~\ref{tab:ddpm}a). On these families, the DDPM is more accurate: the median relative errors of the four properties lie between $3.2\%$ and $3.6\%$, compared with $6.5\%$ to $10.3\%$ for stage~1, and all four properties are within $10\%$ for $67\%$ of the targets, compared with $29\%$. Unlike stage~1, the DDPM also controls $\nu_{xy}$. The volume fraction follows that of the target samples more closely, and all DDPM structures are classified as the intended class, compared with $92\%$. With $M = 1{,}000$, a model whose weights are all trained thus learns the relation between properties and structure more accurately than the property LoRA adapter on the frozen pretrained UNet.

\begin{table}[htbp]
  \centering
  \caption{Comparison of the proposed approach with the DDPM trained from
  scratch. (a) Stage~1 without a family LoRA adapter on the 198 held-out
  samples of the source families, with one generated structure per target; the
  four values are given in the order $E_x$, $E_y$, $G_{xy}$, $\nu_{xy}$, and the
  DDPM entries span both DDPM columns, since without the family LoRA adapter
  the two refer to the same model. (b, c) Complete approach, with a family LoRA
  adapter trained on the same $k = 20$ images, for the 100 VoronoiMedium
  targets. The last row of (b) and (c) counts the targets for which the
  property criterion is met and the structure is classified as VoronoiMedium.
  The last column refers to the family LoRA adapter of rank $r = 32$. Entries
  without a unit are percentages of the targets.}
  \label{tab:ddpm}
  \small
  \setlength{\tabcolsep}{4pt}
  \begin{tabular}{lccccc}
    \hline
    & \multicolumn{2}{c}{Proposed approach} & \multicolumn{2}{c}{DDPM, $r = 16$}
      & DDPM, $r = 32$ \\
    \cline{2-3} \cline{4-5} \cline{6-6}
    Metric & $N = 1$ & $N = 8$ & $N = 1$ & $N = 8$ & $N = 8$ \\
    \hline
    \multicolumn{6}{l}{\textit{(a) Source families, 198 targets, single generation}} \\
    \quad Median relative error (\%) & \multicolumn{2}{c}{9.0/10.3/7.1/6.5}
      & \multicolumn{3}{c}{3.2/3.3/3.6/3.3} \\
    \quad $R^2$ & \multicolumn{2}{c}{0.49/0.51/0.60/$-$0.20}
      & \multicolumn{3}{c}{0.74/0.85/0.91/0.60} \\
    \quad $R^2$ of the volume fraction & \multicolumn{2}{c}{0.83} & \multicolumn{3}{c}{0.97} \\
    \quad All four properties within 10\% & \multicolumn{2}{c}{29} & \multicolumn{3}{c}{67} \\
    \quad Appearance score & \multicolumn{2}{c}{92} & \multicolumn{3}{c}{100} \\
    \multicolumn{6}{l}{\textit{(b) VoronoiMedium, 100 targets, $E_x$-only mode}} \\
    \quad Median error of $E_x$ (\%)         & 8.0 & 1.2 & 4.8 & 0.8 & 0.9 \\
    \quad $E_x$ within 10\%                   & 59  & 96  & 62  & 93  & 92  \\
    \quad $E_x$ within 2\%                    & 13  & 62  & 29  & 73  & 71  \\
    \quad Appearance score                    & 92  & 89  & 80  & 79  & 80  \\
    \quad $E_x$ within 10\% and VoronoiMedium & 51  & 85  & 46  & 75  & 74  \\
    \multicolumn{6}{l}{\textit{(c) VoronoiMedium, 100 targets, full mode}} \\
    \quad Median error of $E_x$ (\%)         & 7.4  & 4.8 & 5.4 & 2.4 & 2.0 \\
    \quad All four properties within 10\%     & 31   & 47  & 43  & 64  & 64  \\
    \quad Median four-property mean error (\%) & 13.5 & 5.6 & 8.0 & 3.0 & 3.4 \\
    \quad Appearance score                    & 93   & 93  & 73  & 70  & 71  \\
    \quad All four within 10\% and VoronoiMedium & 24 & 41  & 28  & 46  & 45  \\
    \hline
  \end{tabular}
\end{table}

For the new family, the comparison depends on the criterion (Table~\ref{tab:ddpm}b,c). In the $E_x$-only mode, the property accuracy of the two approaches is similar. With best-of-8 selection, the median error of $E_x$ is $0.8\%$ for the DDPM and $1.2\%$ for the proposed approach, $73\%$ and $62\%$ of the targets are within $2\%$, and $93\%$ and $96\%$ are within $10\%$. In the full mode, the DDPM is more accurate. After selection, all four properties are within $10\%$ for $64\%$ of the targets, compared with $47\%$, and the median of the mean error of the four properties is $3.0\%$, compared with $5.6\%$.

\begin{figure}[htbp]
  \centering
  \includegraphics[width=\textwidth]{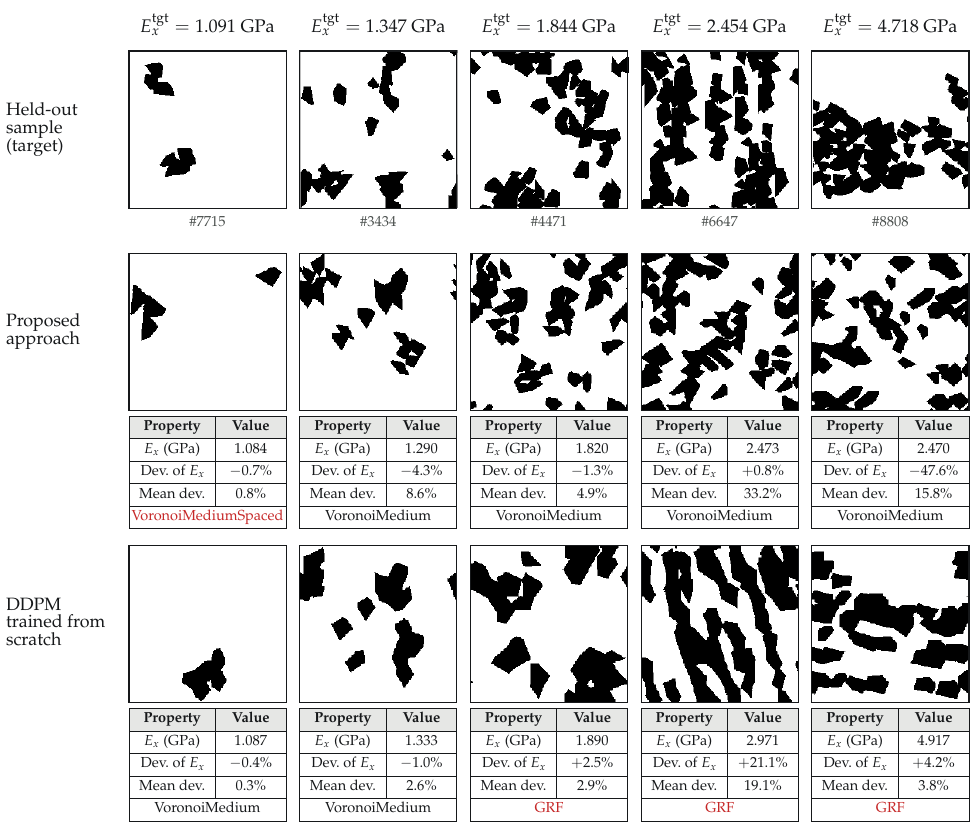}
    \caption{Examples for the five targets, ordered by $E_x^{\mathrm{tgt}}$. The held-out samples whose properties define the targets are shown with their dataset indices. Each generated structure is the best of eight candidates; the table below it gives the computed $E_x$, its deviation from $E_x^{\mathrm{tgt}}$, the mean relative deviation of the four properties, and the family assigned by the classifier, shown in red if it is not VoronoiMedium.}
  \label{fig:ddpm_examples}
\end{figure}

The appearance of the new family, in contrast, is reproduced more reliably by the proposed approach. After selection, $70\%$ and $79\%$ of the DDPM structures are classified as VoronoiMedium in the full and $E_x$-only modes, compared with $93\%$ and $89\%$. The difference is not caused by the selection: over all 800 candidates of each mode, the fraction is $72\%$ and $80\%$ for the DDPM and $92\%$ for the proposed approach in both modes. The other selected DDPM structures are classified as GRF ($15\%$ and $17\%$ of the targets), VoronoiMediumSpaced ($14\%$ and $4\%$), and, in one case, VoronoiLarge, all of which are source families. None of the structures of the proposed approach is classified as GRF; all of its remaining structures are classified as VoronoiMediumSpaced. In the full mode, the fraction of selected DDPM structures classified as GRF increases with the target modulus, from 1 of 33 targets in the lower third of $E_x^{\mathrm{tgt}}$ to 5 of 33 and 9 of 34 in the middle and upper thirds; in the $E_x$-only mode, there is no such trend. Fig.~\ref{fig:ddpm_examples} shows examples for the five targets of Fig.~\ref{fig:zeroshot_examples}, in which GRF occurs more often than over all targets. For the three higher targets, the selected DDPM structures contain larger or elongated, band-like stiff regions that do not occur in the held-out samples shown and are classified as GRF, whereas the structures of the proposed approach consist of clustered polygonal grains, like the held-out samples. If a target is counted as met only when the property criterion is satisfied and the selected structure is classified as VoronoiMedium, the two approaches are close: $85\%$ and $75\%$ of the targets for the proposed approach and the DDPM in the $E_x$-only mode ($E_x$ within $10\%$), and $41\%$ and $46\%$ in the full mode (all four properties within $10\%$).

The lower capacity of the family LoRA adapter of the DDPM does not explain the difference in appearance. With the adapter of rank~32, $71\%$ and $80\%$ of the selected DDPM structures are classified as VoronoiMedium in the full and $E_x$-only modes, compared with $70\%$ and $79\%$ at rank~16, and the fractions over all candidates are $73\%$ and $80\%$. The property accuracy is also nearly unchanged (Table~\ref{tab:ddpm}).

The proposed approach requires considerably less training (Table~\ref{tab:ddpm_setup}). The training loop of stage~1 takes 39~min, compared with 6~h 50~min for the DDPM, i.e., about one tenth of the time. Stage~1 trains $5.07$~million parameters and processes $80{,}000$ training samples, compared with $144$~million parameters and $3.2$~million samples for the DDPM. Both draw these samples from the same $72{,}000$ augmented training samples, so that the DDPM passes over them about 44 times and stage~1 about once. Training the family LoRA adapter takes 11~min in both cases. The lower training cost is obtained with a larger network. The UNet of the proposed approach, together with the property encoder, has about 861~million parameters, six times as many as the DDPM, and this network is evaluated at every sampling step. A limitation of the comparison is that each model was trained once, with a single set of $k$ images, and that only one architecture and training configuration of the DDPM was considered.

In summary, a DDPM trained from scratch on the stage-1 data learns the relation between properties and structure more accurately than the property LoRA adapter, both on the source families and, in the full mode, for the new family. For the task considered here, however, a generated structure is useful only if it also belongs to the new family, which is known from only $k = 20$ images, and in this respect the proposed approach has three advantages. First, it reproduces the new family's appearance more reliably. Of its selected structures, $89\%$ to $93\%$ are classified as VoronoiMedium and none as GRF, compared with $70\%$ to $79\%$ and $15\%$ to $17\%$ for the DDPM. This difference is already present among all candidates before the selection and remains when the family LoRA adapter of the DDPM is enlarged to $3.02$~million parameters. Second, if a target is counted as met only when the selected structure also belongs to the new family, the proposed approach meets $85\%$ of the targets in the $E_x$-only mode, compared with $75\%$ for the DDPM, and a similar fraction in the full mode, $41\%$ compared with $46\%$. Third, stage~1 trains $5.07$ instead of $144$~million parameters and requires about one tenth of the training time. The benefit of the pretrained model therefore lies not in a more accurate property control but in reproducing the appearance of a new family from few images at a low training cost.

\subsection{Limitations}
\label{subsec:results_limitations}

The limitations of the proposed approach can be summarized as follows. First, the accuracy decreases for high target moduli and beyond the range of the training images. For VoronoiMedium, the probability $F_8$ of Eq.~\eqref{eq:best_of_n} decreases to $83\%$, $70\%$, and $49\%$ at 5, 6, and 8~GPa, where the number of high-modulus training images is limited (Section~\ref{subsec:results_main}), and the same occurs for the stiffest targets of GRF and VoronoiLarge and for the extrapolated target of RGlyph (Section~\ref{subsec:results_families}). Second, the $R^2$ of $\nu_{xy}$ is low: in the full mode, it is $0.03$ for a single generation and $0.75$ after selection, compared with $0.91$ to $0.94$ for the moduli. This is mainly a consequence of the narrow range of $\nu_{xy}$, because $R^2$ compares the errors with the spread of the targets. On the source families, even randomly assigned targets give a median error of only $9.6\%$ for $\nu_{xy}$, compared with $28.6\%$ to $34.0\%$ for the moduli (Table~\ref{tab:stage1}), so that an error that is small for the moduli is large compared with the spread of $\nu_{xy}$. For a single generation, the median error of $\nu_{xy}$, $8.0\%$, is similar to those of the moduli, but its $R^2$ is $0.03$, compared with $0.68$ to $0.79$; after selection, its median error of $3.1\%$ is the smallest of the four properties (Table~\ref{tab:main}). Third, the evaluation is restricted to two-dimensional, two-phase, linear elastic microstructures with a single set of constituent properties. Nevertheless, these limitations do not affect the central capability of the approach. Once stage~1 is trained, a new microstructure family is covered by training a family LoRA adapter on only $k = 20$ of its images, after which structures of this family with prescribed properties can be generated on demand for any number of targets within the property range of the training images. With the same settings, this holds for four MICRO2D families and for a synthetic family RGlyph outside the dataset.

\section{Conclusion}
\label{sec:conclusions}

This work extended Stable Diffusion~1.5 to the design of microstructures that belong to a family known only from a few images and match prescribed homogenized properties. Property conditioning is learned once from labeled microstructures of nine source families with a property encoder and a property LoRA adapter, the appearance of the target family is learned from its $k$ images with a family LoRA adapter, and the best of $N$ generated candidates is selected with an FFT-preconditioned homogenization solver. For VoronoiMedium with $k = 20$ and $N = 8$, $E_x$ is within $10\%$ of the target for $96\%$ of the targets when only $E_x$ is specified, all four elastic properties are within $10\%$ for $47\%$ of the targets when all four are specified, and $89\%$ to $93\%$ of the selected structures are classified as VoronoiMedium. Separating property learning from appearance learning is essential for this result, since the $k$ images alone provide either no property control or a less accurate one. Best-of-$N$ selection compensates the scatter of single generations, and Eq.~\eqref{eq:best_of_n} estimates the number of candidates required. Covering a new family requires only a family LoRA adapter trained on as few as five images, stage~1 requires about 100 labeled images per source family, and the approach transfers without changes to three further MICRO2D families and to a synthetic family outside the dataset. Compared with a DDPM trained from scratch, it keeps the generated structures in the target family more consistently, at about one tenth of the stage-1 training time. The accuracy decreases for stiff targets and beyond the range of the training images, and the Poisson's ratio is controlled mainly through the selection. Future work includes three-dimensional microstructures, other physical properties, and families known only from experimental images.

\section*{Acknowledgments}
This research was supported by the NVIDIA Academic Grant Program using NVIDIA RTX PRO 6000 Blackwell Max-Q Workstation Edition GPUs.

\begin{appendix}
\normalsize{

\section{Cross-attention in the Stable Diffusion~1.5 UNet}
\label{app:cross_attn}

Each of the 16 transformer blocks of the Stable Diffusion~1.5 UNet contains a self-attention layer and a cross-attention layer. At a given block, let $\mathbf{X} \in \mathbb{R}^{n_{\mathrm{pos}} \times C}$ denote the image features, with $n_{\mathrm{pos}}$ spatial positions and $C$ channels, and let $\mathbf{c} \in \mathbb{R}^{(L + n_{\mathrm{tok}}) \times d_c}$ denote the condition of Eq.~\eqref{eq:condition}. Each attention layer has $h = 8$ heads of dimension $d = C/h$. Table~\ref{tab:attn_shapes} lists the quantities computed in the two layers, and Table~\ref{tab:sd_blocks} gives $C$, $n_{\mathrm{pos}}$, and $d$ for each transformer block. The key and value projections of the cross-attention layers, $W_k$ and $W_v$, have the shape $C \times d_c$; in \texttt{down\_blocks.0}, for example, they are $320 \times 768$ matrices. Their shapes depend only on the token dimension $d_c$ and not on the number of condition tokens. Accordingly, the UNet implementation of the diffusers library accepts condition sequences of any length. The length of $L = 77$ tokens used by Stable Diffusion is the maximum sequence length of the CLIP tokenizer, and the $n_{\mathrm{tok}} = 4$ property tokens are appended to it without changing the shape of any weight of the UNet.

\begin{table}[htbp]
  \centering
  \caption{Quantities in the self- and cross-attention layers of one
  transformer block. The attention weights are computed separately for each of
  the $h$ heads.}
  \label{tab:attn_shapes}
  \small
  \begin{tabular}{llll}
    \hline
    Quantity & Self-attention & Cross-attention & Shape (cross-attention) \\
    \hline
    Query $\mathbf{Q}$ & $\mathbf{X} W_q^{\top}$ & $\mathbf{X} W_q^{\top}$,
      $W_q \in \mathbb{R}^{C\times C}$ & $n_{\mathrm{pos}} \times C$ \\
    Key $\mathbf{K}$ & $\mathbf{X} W_k^{\top}$ & $\mathbf{c}\, W_k^{\top}$,
      $W_k \in \mathbb{R}^{C\times d_c}$ & $(L + n_{\mathrm{tok}}) \times C$ \\
    Value $\mathbf{V}$ & $\mathbf{X} W_v^{\top}$ & $\mathbf{c}\, W_v^{\top}$,
      $W_v \in \mathbb{R}^{C\times d_c}$ & $(L + n_{\mathrm{tok}}) \times C$ \\
    Attention weights & $\mathrm{softmax}(\mathbf{Q}\mathbf{K}^{\top}/\sqrt{d})$
      & $\mathrm{softmax}(\mathbf{Q}\mathbf{K}^{\top}/\sqrt{d})$
      & $n_{\mathrm{pos}} \times (L + n_{\mathrm{tok}})$ per head \\
    Output & weights $\times\,\mathbf{V}$, then $W_{\mathrm{out}}$
      & weights $\times\,\mathbf{V}$, then $W_{\mathrm{out}} \in \mathbb{R}^{C\times C}$
      & $n_{\mathrm{pos}} \times C$ \\
    \hline
  \end{tabular}
\end{table}

\begin{table}[htbp]
  \centering
  \caption{Transformer blocks of the Stable Diffusion~1.5 UNet for a
  $4\times64\times64$ latent ($512\times512$ image). Each block contains one
  self-attention and one cross-attention layer, each with the projections
  $W_q$, $W_k$, $W_v$, and $W_{\mathrm{out}}$, which gives the
  $16 \times 8 = 128$ linear layers adapted by the LoRA adapters.}
  \label{tab:sd_blocks}
  \begin{tabular}{lccccc}
    \hline
    Location & Blocks & $C$ & Resolution & $n_{\mathrm{pos}}$ & $d = C/8$ \\
    \hline
    \texttt{down\_blocks.0} & 2 & 320  & $64\times64$ & 4096 & 40 \\
    \texttt{down\_blocks.1} & 2 & 640  & $32\times32$ & 1024 & 80 \\
    \texttt{down\_blocks.2} & 2 & 1280 & $16\times16$ & 256  & 160 \\
    \texttt{mid\_block}     & 1 & 1280 & $8\times8$   & 64   & 160 \\
    \texttt{up\_blocks.1}   & 3 & 1280 & $16\times16$ & 256  & 160 \\
    \texttt{up\_blocks.2}   & 3 & 640  & $32\times32$ & 1024 & 80 \\
    \texttt{up\_blocks.3}   & 3 & 320  & $64\times64$ & 4096 & 40 \\
    \hline
    Total & 16 & & & & \\
    \hline
  \end{tabular}
\end{table}

\section{Dataset and solver validation}
\label{app:dataset}

\subsection{MICRO2D dataset}

The microstructures of MICRO2D were generated with local--global decomposition models conditioned on 2-point statistics, which were selected to be as diverse as possible~\cite{robertson2024micro2d}. Table~\ref{tab:micro2d_classes} lists the number of microstructures in each of the ten families and the median of $E_x$ over each family.

\begin{table}[htbp]
  \centering
  \caption{Number of microstructures and median effective Young's modulus $E_x$ of the ten MICRO2D families, for the constituent properties used in this work (set~2 in Table~\ref{tab:micro2d_sets}).}
  \label{tab:micro2d_classes}
  \begin{tabular}{lrc}
    \hline
    Family & Microstructures & Median $E_x$ (GPa) \\
    \hline
    AngEllipse          & 8{,}000  & 1.550 \\
    GRF                 & 10{,}000 & 1.799 \\
    NBSA                & 1{,}634  & 2.366 \\
    RandomEllipse       & 8{,}000  & 1.745 \\
    VoidSmall           & 9{,}989  & 1.806 \\
    VoidSmallBig        & 10{,}000 & 1.769 \\
    VoronoiLarge        & 10{,}000 & 1.785 \\
    VoronoiMedium       & 10{,}000 & 1.808 \\
    VoronoiMediumSpaced & 9{,}756  & 1.727 \\
    VoronoiSmall        & 10{,}000 & 1.843 \\
    \hline
    Total               & 87{,}379 & -- \\
    \hline
  \end{tabular}
\end{table}

For every microstructure, MICRO2D reports the effective elastic constants $E_x$, $E_y$, $\nu_{xy}$, $\nu_{yx}$, and $G_{xy}$, together with two effective thermal conductivities, for the six sets of constituent properties listed in Table~\ref{tab:micro2d_sets}. In all sets, both phases are linear elastic and isotropic, with a Poisson's ratio of 0.3. Only the elastic constants of set~2 are used in this work. They were computed by periodic finite element homogenization under plane stress in three load cases, uniaxial tension in $x$, uniaxial tension in $y$, and pure shear, with an applied stress of 1~MPa~\cite{robertson2024micro2d}.

\begin{table}[htbp]
  \centering
  \caption{Young's moduli of the two phases in the six sets of constituent properties of MICRO2D, in the order of the original publication. Set~2 is used in this work.}
  \label{tab:micro2d_sets}
  \begin{tabular}{ccc}
    \hline
    & \multicolumn{2}{c}{Young's modulus (GPa)} \\
    Set & Black phase & White phase \\
    \hline
    1 & 10   & 1    \\
    2 & 100  & 1    \\
    3 & 1000 & 1    \\
    4 & 1    & 10   \\
    5 & 1    & 100  \\
    6 & 1    & 1000 \\
    \hline
  \end{tabular}
\end{table}

\subsection{Validation of the homogenization solver}

The solver of Section~\ref{subsec:dataset} prescribes a unit macroscopic strain in each load case, whereas the dataset labels were computed under a prescribed stress. Under linear elasticity, both settings give the same effective stiffness. The solver was validated against the dataset labels on 1{,}000 microstructures, 100 drawn at random from each of the ten families. For each property, the relative error is the absolute difference between the solver result and the dataset label, divided by the absolute value of the label. Table~\ref{tab:solver_validation} summarizes its distribution in double (float64) and single (float32) precision. In float32, the precision used for all property evaluations in this work, the maximum relative error over the 1{,}000 microstructures is $5.3 \times 10^{-6}$. In float64, it is $3.1 \times 10^{-7}$ for the moduli and $2.6 \times 10^{-6}$ for $\nu_{xy}$.

\begin{table}[htbp]
  \centering
  \caption{Relative error of the solver with respect to the MICRO2D labels on 1{,}000 microstructures (100 per family). Each entry gives the median / 95th percentile / maximum.}
  \label{tab:solver_validation}
  \begin{tabular}{lcc}
    \hline
    & \multicolumn{2}{c}{Relative error} \\
    Property & float64 & float32 \\
    \hline
    $E_x$      & $3.9\times10^{-8}$ / $1.5\times10^{-7}$ / $3.1\times10^{-7}$
               & $1.9\times10^{-7}$ / $5.3\times10^{-7}$ / $1.3\times10^{-6}$ \\
    $E_y$      & $3.9\times10^{-8}$ / $1.4\times10^{-7}$ / $3.0\times10^{-7}$
               & $8.0\times10^{-7}$ / $1.5\times10^{-6}$ / $3.4\times10^{-6}$ \\
    $\nu_{xy}$ & $2.6\times10^{-7}$ / $1.1\times10^{-6}$ / $2.6\times10^{-6}$
               & $6.0\times10^{-7}$ / $1.8\times10^{-6}$ / $5.0\times10^{-6}$ \\
    $G_{xy}$   & $2.3\times10^{-8}$ / $5.3\times10^{-8}$ / $1.6\times10^{-7}$
               & $1.5\times10^{-7}$ / $8.4\times10^{-7}$ / $5.3\times10^{-6}$ \\
    \hline
  \end{tabular}
\end{table}

Fig.~\ref{fig:solver_validation} shows six representative microstructures from six of the ten families, together with the dataset labels, the solver results in both precisions, and the corresponding relative errors. These examples cover stiff-phase volume fractions from $0.10$ to $0.47$ and effective moduli $E_x$ from $1.25$ to $13.9$~GPa. They include a strongly anisotropic case, VoronoiLarge, with $E_x / E_y \approx 5.5$. Across all six examples and four properties, the relative error is between $1.3 \times 10^{-9}$ and $1.1 \times 10^{-6}$ in float64, and at most $2.3 \times 10^{-6}$ in float32. In every case, the solver results agree with the dataset labels to at least five significant digits.

\begin{figure}[htbp]
  \centering
  \includegraphics[width=\textwidth]{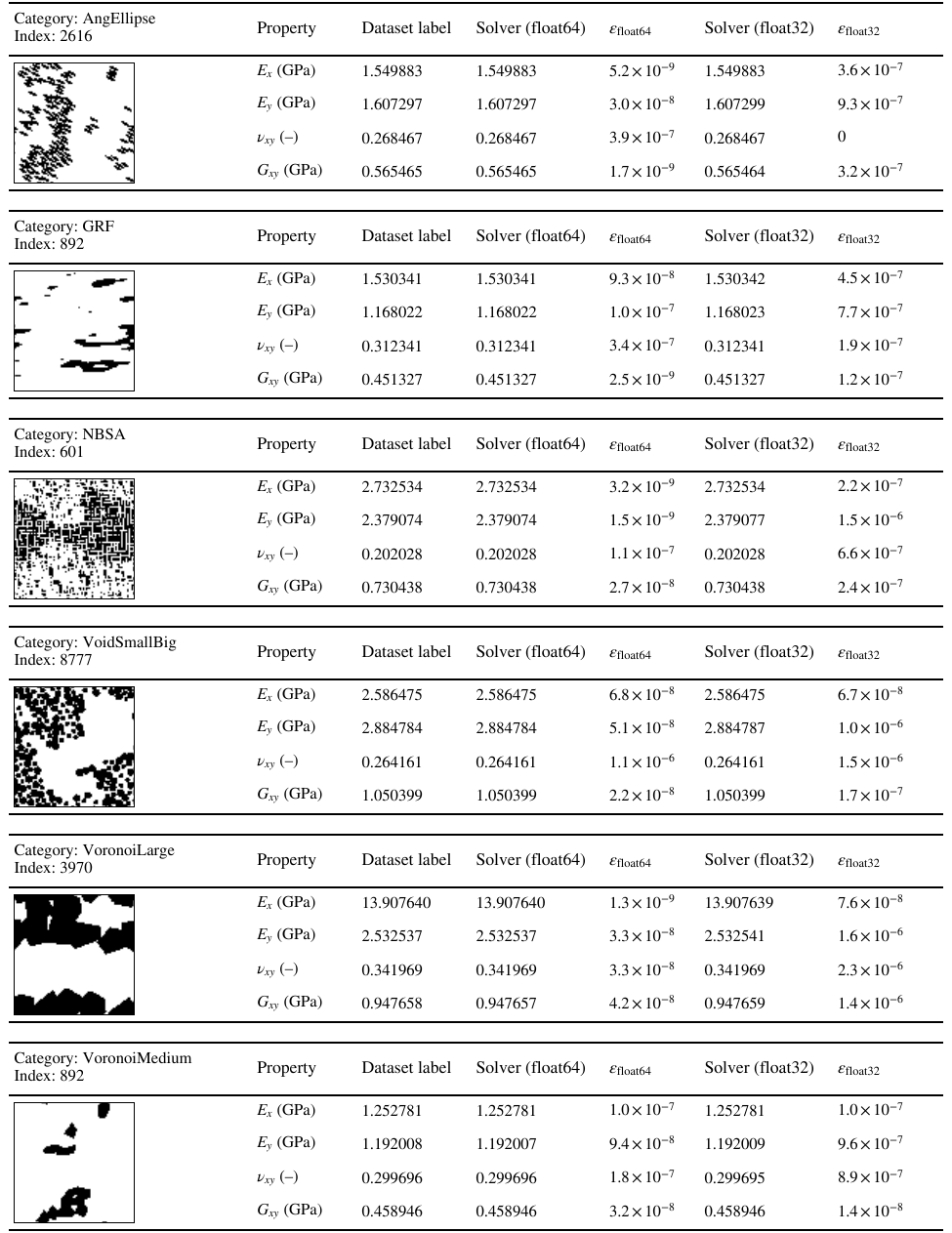}
  \caption{Comparison between the MICRO2D labels~\cite{robertson2024micro2d} and the effective properties computed by the solver in double (float64) and single (float32) precision for six representative microstructures. Black and white pixels denote the stiff (100~GPa) and compliant (1~GPa) phases, respectively. The horizontal and vertical directions of each image correspond to the $x$ and $y$ directions.}
  \label{fig:solver_validation}
\end{figure}
\section{Implementation details}
\label{app:impl}

Table~\ref{tab:hyperparams} summarizes the training settings of the two stages.

\begin{table}[htbp]
  \centering
  \caption{Implementation details of stage~1 (property LoRA adapter) and
  stage~2 (family LoRA adapter). Both stages use the noise schedule of Stable
  Diffusion~1.5, with $T = 1000$ and a scaled-linear schedule from
  $\beta_1 = 0.00085$ to $\beta_T = 0.012$, $\boldsymbol{\epsilon}$-prediction,
  and timesteps sampled uniformly.}
  \label{tab:hyperparams}
  \small
  \begin{tabular}{lll}
    \hline
    Item & Stage 1 & Stage 2 \\
    \hline
    Trainable modules & Property encoder $\tau(\cdot)$, null token $\varnothing$, & Family LoRA adapter $\Delta W_{\mathrm{fam}}$ \\
                      & property LoRA adapter $\Delta W_{\mathrm{prop}}$ & \\
    Frozen modules & UNet, VAE, CLIP text encoder & UNet with merged $\Delta W_{\mathrm{prop}}$ \\
                   & & (scale 1.0), $\tau(\cdot)$, $\varnothing$, VAE, \\
                   & & CLIP text encoder \\
    Training data & $M = 1{,}000$ images of each & $k = 20$ VoronoiMedium images \\
                  & of the 9 source families & \\
    Augmentation & 8 dihedral transformations, & 8 dihedral transformations, \\
                 & random circular latent shift & random circular latent shift \\
    Training samples & 72{,}000 & 160 \\
    Prompt & ``a black and white $\langle$family$\rangle$ microstructure''
           & ``a black and white [V] microstructure'' \\
    Property condition & $\tau(\mathbf{p})$, replaced by $\varnothing$ & $\tau(\mathbf{p})$, replaced by $\varnothing$ \\
                       & with probability 0.1 & with probability 0.1 \\
    LoRA layers & $W_q$, $W_k$, $W_v$, $W_{\mathrm{out}}$ of self- and & $W_q$, $W_k$, $W_v$, $W_{\mathrm{out}}$ of self- and \\
                & cross-attention (128 layers) & cross-attention (128 layers) \\
    LoRA rank / scaling & $r = 16$, $\alpha = 16$ & $r = 16$, $\alpha = 16$ \\
    Trainable parameters (million) & $1.88$ (encoder) $+$ $3.19$ (LoRA) & $3.19$ \\
    Loss & Eq.~\eqref{eq:ldm_loss} & Eq.~\eqref{eq:ldm_loss} \\
    Offset noise strength $\lambda$ & 0.1 & 0.1 \\
    Optimizer & AdamW, weight decay $10^{-2}$ & AdamW, weight decay $10^{-2}$ \\
    Learning rate (constant) & $10^{-4}$ (LoRA), $3\times10^{-4}$ (encoder) & $10^{-4}$ \\
    Gradient clipping & 1.0 & 1.0 \\
    Precision & bfloat16 & float32 weights, bfloat16 forward pass \\
    Batch size / steps & 8 / 10{,}000 & 4 / 3{,}000 \\
    GPU & one NVIDIA H200 NVL & one NVIDIA H200 NVL \\
    \hline
  \end{tabular}
\end{table}

\section{Typical values of the unspecified properties}
\label{app:typical}

In the $E_x$-only mode, the unspecified properties $E_y$, $\nu_{xy}$, and $G_{xy}$ are set to typical values obtained by regression on the $k$ training images of the family (Section~\ref{subsec:impl_generation}). To assess this choice, the regression is compared with two constant values computed from the same data: the mean, taken as the geometric mean for the moduli and the arithmetic mean for $\nu_{xy}$, and the median. All three are computed from the $k = 20$ training images of each family and their dihedral transformations, and no information from the evaluation targets is used. Each is evaluated by how well it predicts the actual properties of the 100 held-out samples of the family, whose $E_x$ is used as the target. Table~\ref{tab:typical} lists the median relative errors. In this appendix, unlike in Section~\ref{subsec:results_main}, $R^2$ denotes the coefficient of determination of the least-squares fit on the training data.

\begin{table}[htbp]
  \centering
  \caption{Prediction of the unspecified properties of the 100 held-out samples
  of each family from their $E_x$. Regression: least-squares fit of
  $\ln E_y$, $\nu_{xy}$, and $\ln G_{xy}$ on $\ln E_x$; mean and median:
  constant values. $R^2$: coefficient of determination of the fit. The errors
  are medians over the 100 samples of the relative error between the predicted
  and the actual value.}
  \label{tab:typical}
  \small
  \begin{tabular}{llcccc}
    \hline
    & & & \multicolumn{3}{c}{Median relative error (\%)} \\
    \cline{4-6}
    Family & Property & $R^2$ of fit & Regression & Mean & Median \\
    \hline
    VoronoiMedium & $E_y$      & 0.57 & 15.9 & 41.4 & 39.0 \\
                  & $\nu_{xy}$ & 0.01 &  9.8 &  9.6 &  9.3 \\
                  & $G_{xy}$   & 0.84 &  9.0 & 33.0 & 30.8 \\
    \hline
    AngEllipse    & $E_y$      & 0.46 & 13.5 & 27.7 & 27.5 \\
                  & $\nu_{xy}$ & 0.00 &  8.0 &  7.8 &  7.0 \\
                  & $G_{xy}$   & 0.80 &  6.9 & 22.9 & 23.2 \\
    \hline
    GRF           & $E_y$      & 0.14 & 33.7 & 34.3 & 31.9 \\
                  & $\nu_{xy}$ & 0.03 & 13.4 & 12.7 & 14.3 \\
                  & $G_{xy}$   & 0.39 & 18.7 & 35.1 & 32.5 \\
    \hline
    VoronoiLarge  & $E_y$      & 0.41 & 21.2 & 40.6 & 35.7 \\
                  & $\nu_{xy}$ & 0.04 & 12.7 & 15.1 &  9.6 \\
                  & $G_{xy}$   & 0.76 & 10.7 & 31.3 & 29.7 \\
    \hline
  \end{tabular}
\end{table}

For $G_{xy}$, the regression is more accurate than the constant values in all four families, with median errors of $6.9\%$ to $18.7\%$ compared with $22.9\%$ to $35.1\%$. For $E_y$, it is more accurate for VoronoiMedium, AngEllipse, and VoronoiLarge, with $13.5\%$ to $21.2\%$ compared with $27.5\%$ to $41.4\%$. For GRF, whose fit of $\ln E_y$ has $R^2 = 0.14$, the three predictions of $E_y$ have similar errors of $31.9\%$ to $34.3\%$. The Poisson's ratio is only weakly correlated with $E_x$ in all four families, with $R^2 \le 0.04$, and the regression is not more accurate than the constant values. Its error exceeds that of the better constant value by at most one percentage point, except for VoronoiLarge, where the median gives $9.6\%$ and the mean $15.1\%$, compared with $12.7\%$ for the regression. A constant value, moreover, ignores the strong dependence of $E_y$ on $E_x$ and can combine a target $E_x$ with an inconsistent $E_y$. For VoronoiMedium and VoronoiLarge, the ratio of a constant (geometric-mean) $E_y$ to $E_x^{\mathrm{tgt}}$ lies outside the range of $E_y/E_x$ in the training data for 10 and 7 of the 100 targets, respectively, compared with none for the regression.

}
\end{appendix}

\bibliographystyle{elsarticle-num} 
\bibliography{references}

\end{document}